# Title

- Robust kagome superlattice self-assembly via geometric selection

**Authors**

Ruijian Zhu[1,2], Yanting Wang[1,2,3]*

**Affiliations**

[1] Institute of Theoretical Physics, Chinese Academy of Sciences, 55 East Zhongguancun Road, P. O. Box 2735, Beijing 100190, China

[2] School of Physical Sciences, University of Chinese Academy of Sciences, 19A Yuquan Road, Beijing 100049, China

[3] State Key Laboratory of Surface Physics and Department of Physics, Fudan University, Shanghai 200433, China

* wangyt@itp.ac.cn

# Abstract

The kagome superlattice is an important open architecture in condensed-matter physics and materials science, supporting unusual electronic, optical and mechanical properties across diverse systems. Nevertheless, self-assembling this structure from simple building blocks remains a longstanding challenge because conventional routes face narrow design tolerances, kinetic trapping, and competing dense-packing phases. Here we introduce a geometric selection scheme for monomer design that bypasses these limitations: a set of simple geometric conditions selects a kagome-compatible local motif and propagates this energetically preferred coordination into lattice-scale order. Molecular dynamics simulations of ball-stick polygons validate the scheme by showing that diverse types of monomers obeying this scheme, irrespective of convexity or symmetry, robustly crystallize into kagome superlattices over broad thermal parameter ranges. Moreover, the pore size and shape of the kagome superlattice are independently tunable through monomer geometry, and assembly across all successful designs proceeds without competing intermediates and thus avoids trapping into metastable states. We further propose experimentally plausible implementations spanning more than three orders of magnitude in length, from molecular crystals to patchy colloids. The geometric selection principle may also extend to other complex structures with uniform local environments, potentially facilitating the experimental realization of functional materials.

# MAIN TEXT

The kagome lattice, a regular network of corner-sharing triangles[1–3], provides a versatile platform for quantum spin liquids[4,5], topological quantum states[6–8] and unconventional superconductivity[9,10]. This architecture has also been utilized in photonic crystal fibers[11], mechanical metamaterials[12,13] and porous frameworks[14,15]. Kagome structures recur from atomic to millimeter scales and support unique physical phenomena in otherwise unrelated materials. This broad applicability calls for a transferable method of building these structures rather than separate solutions for individual material platforms[3].

Kagome structures have traditionally been realized in chemically synthesized crystals[16,17], epitaxial thin films[18,19], and lithographically patterned artificial arrays[20]. The lattice geometries and length scales accessible through these routes depend largely on chemical composition, substrate matching, and the fabrication template. By contrast, self-assembly offers an alternative approach in which building-block geometry and interactions can be programmed[21,22], enabling systematic control over assembled structures across different systems.

Previous self-assembly strategies encode kagome coordination directly in either building-block shape or interparticle interactions. One class imposes the required fourfold node through monomer shape and contact geometry. Examples include X-shaped DNA constructs[23], colloids with directional attractions[24], facet-aligned gold bipyramids[25], and non-convex dumbbells[26]. In each case, the local structure is fixed by the prescribed geometry and is therefore sensitive to angular deviations, which may distort the assembled kagome superlattice unless the building blocks are precisely tailored[25]. Another class encodes the target lattice into the pair potential of point particles[27–29], but the required multi-featured interaction profiles are difficult to realize experimentally[30,31].

The self-assembly of triblock Janus colloids[32] offers a distinct entropy-driven route[33] in which the spherical shape and broad polar patches of the colloids do not explicitly reproduce the kagome motif. A recent inverse-design study on patchy particles also identified a similar patch arrangement that stabilizes the kagome superlattice[34]. However, triblock Janus self-assembly requires out-of-plane rotation[33,35] and remains susceptible to kinetic trapping[32,36] and competing crystal states[33,35,37].

These advances have established several routes to kagome superlattices, but successful assembly remains confined to a limited set of case-specific monomer designs. What is still lacking is a unified framework that systematically generates a broad family of simple monomers for predictable and robust kagome assembly. We therefore ask the question: can geometric constraints derived from the target lattice make its local coordination energetically preferred under simple isotropic attraction? Such a construction would provide a fundamentally different forward-design principle.

Here we demonstrate that such a principle does exist. Three geometric conditions make the locally preferred packing of interaction sites commensurate with the kagome coordination, allowing the target lattice to emerge from monomers with diverse shapes, including asymmetric and non-convex forms. Using ball-stick polygons as simplified representations of molecules or anisotropic colloids[38–41], molecular dynamics (MD) simulations confirm spontaneous kagome assembly and thermal stability across the tested monomer designs and thermodynamic conditions. The extra geometric degrees of freedom further enable independent tuning of pore size and shape while keeping the assembly pathway simple and direct. Finally, we propose candidate experimental implementations across molecular and colloidal platforms.

## *The geometric selection principle*

A kagome superlattice has a triangular Bravais lattice with a three-site basis forming an equilateral triangle. As shown in Fig. 1(a), each lattice site has four nearest neighbors arranged into two oppositely oriented equilateral triangles. Because point particles with simple isotropic attractions favor dense packing, kagome superlattices are commonly assembled from anisotropic monomers. We therefore identify each lattice site with the center of mass (COM) of the corresponding monomer. To bind four neighbors with two on either side, each monomer should contain two isotropically attractive sites in a dumbbell-like arrangement. This basic consideration leads to the geometric construction illustrated in Fig. 1(b): three attractive sites, one from each of three adjacent monomers, form a small equilateral triangle at the center of the unit cell, with a side length equal to their minimum-energy separation.

To suppress denser competing structures, including the triangular and square lattices shown in Fig. 1(c) and (d), each monomer must further contain a repulsive region that excludes additional neighbors. The first key parameter is the tangential angle between the repulsive region and each attractive site, as depicted in the upper-right panel of Fig. 1(e). If this angle is too large, the second neighboring particle cannot be accommodated; if it is too small, excessive coordination becomes possible. In this tangential-angle construction, the number of neighboring sites that can contact a given attractive site is determined by $N = \min\{[360^\circ / \theta], 6\} - 1$ for finite $\theta$, where $\theta$ is the tangential angle and $[x]$ denotes the greatest integer no larger than $x$. Consequently, matching the kagome coordination number requires $90^\circ < \theta \leq 120^\circ$. The second requirement is that the portions of the six repulsive cores extending into each kagome pore do not overlap one another. This is illustrated in the lower panel of Fig. 1(e), where six ‘dumbbells’ encircle a gray hexagonal pore whose size is determined by the separation $l$ between the two attractive sites on each monomer. Roughly speaking, the monomer length sets an upper bound on its width. Under the angular condition above, this non-overlap requirement is automatically satisfied for a convex core that is mirror-symmetric about the ‘dumbbell’, and the more general case is discussed in Sec. S1 of the Supplementary Information (SI).

The three conditions, sufficient but not necessary for designing kagome-generating monomers, are summarized in Fig. 1(e):

1. Each monomer contains two distinct isotropically attractive sites in a dumbbell-like arrangement;
2. A repulsive region connects the two attractive sites, and the tangential angle between the region and each site satisfies $90^\circ < \theta \leq 120^\circ$;
3. Within each kagome pore, the six contributing portions of the repulsive cores must be pairwise non-overlapping.

The distinction in rule 1 means that sites of the same interaction type attract, whereas sites of different types interact only through short-ranged excluded-volume repulsion. Although unnecessary for some symmetric monomers, this distinction suppresses contacts that are incompatible with the kagome arrangement in general.

Under these three geometric constraints, isotropic attraction between attractive sites selects an X-shaped local arrangement as a result of energy minimization. In a fully coordinated assembly, each monomer is the center of one such cluster and also belongs to the four adjacent clusters. Sharing monomers connects the clusters into corner-sharing triangles around hexagonal pores. Periodically repeating this construction across the plane generates the kagome superlattice. Moreover, the isotropic attraction makes chain-like configurations short-lived rather than metastable. The scheme therefore enables reliable self-assembly for monomers with widely varying geometries.

Triblock Janus colloids[32,33] and related variants[34,42] fit directly into our strategy. Each attractive cap acts as a terminal binding site, and the repulsive equatorial band limits each cap to two neighbors. The reported phase diagram of triblock Janus particles[33] also suggests that a lower tangential-angle limit is required to avoid the triangular lattice, consistent with our criterion.

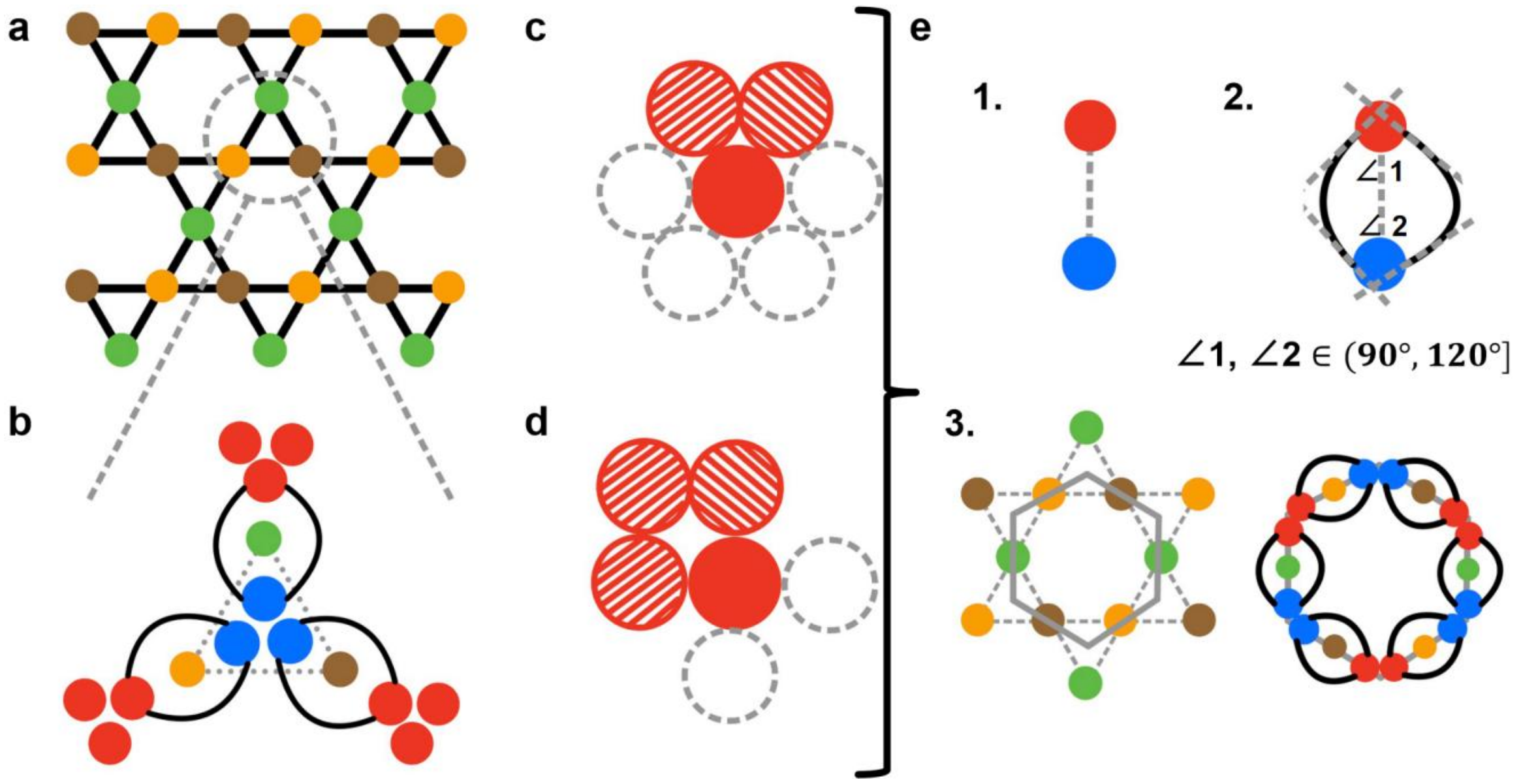

Fig. 1 Geometric selection scheme for kagome self-assembly. (a) Kagome superlattice. Each unit cell contains three lattice sites colored differently. (b) A monomer-resolved view of one unit cell. Each monomer comprises two attractive sites in a dumbbell-like arrangement, shown in red and blue, connected by a black repulsive region. Three adjacent attractive sites contributed by different monomers aggregate into an equilateral triangle commensurate with the lattice geometry. (c) A central attractive site in contact with two neighbors, as required for kagome coordination. (d) A central attractive site contacting three neighbors, as in the competing square lattice. This configuration sets the lower bound on the tangential angles. In (c) and (d), the dashed circles indicate excluded neighbors. (e) Summary of the design rules. Panel 1 indicates the two dumbbell-like attractive sites, panel 2 illustrates the definition of two tangential angles and their range, and panel 3 shows the pore of the superlattice. The gray hexagon marks the pore encircled by the six ‘dumbbells’. The ‘dumbbell’ line divides each repulsive core into two portions, one of which extends into the pore.

### ***Numerical validation via MD simulations***

We then employ the ball-stick polygon model[39,40] to verify the geometric design rules because it explicitly represents interaction sites and permits precise control over the interactions and monomer shape. Each monomer is represented by a polygon with one particle at each vertex and covalent bonds connecting adjacent vertices. As shown in Fig. 2, sites of the same color attract one another through a 12-6 Lennard-Jones (LJ) potential, whereas differently colored attractive-site pairs and all pairs involving black sites interact only through the short-ranged Weeks-Chandler-Andersen (WCA) potential[43]. Strong harmonic bond and angle potentials keep each monomer nearly rigid. At suitable temperatures and densities, monomers initialized in a non-interacting configuration spontaneously aggregate and develop crystalline order. Each simulation runs until the assembly yield reaches an approximately steady value. Further simulation details are provided in the Methods.

We test 16 monomer designs and classify the outcomes as successful, failed, or critical. Successful cases form a kagome superlattice, whereas failed cases favor competing structures that may be either ordered or disordered. Critical cases lie exactly at $\theta = 90°$, the boundary of the angular criterion, and form either a kagome or a square lattice. Here we focus on how the simulation outcomes relate to the design rules, with further details provided in the SI.

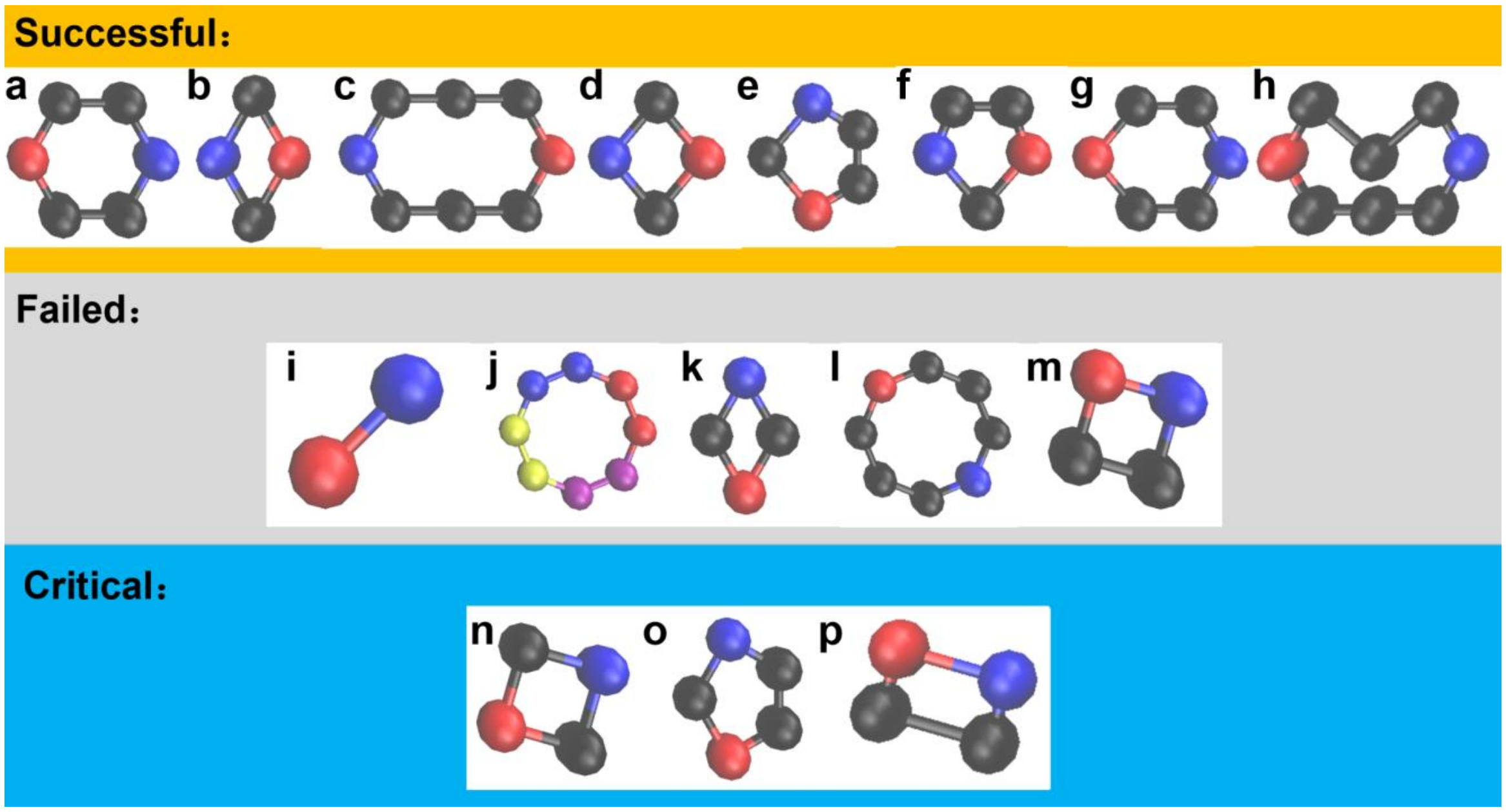

Fig. 2 Sixteen ball-stick polygon designs utilized to verify the geometric selection scheme. Monomers listed in (a) − (h) successfully assemble into kagome superlattices over a broad range of thermodynamic conditions. Monomers shown in (i) − (m) fail to assemble a kagome superlattice. Monomers in (n) − (p) are critical cases of the design principle. Colored sites attract sites of the same color, whereas black sites and unlike-colored attractive-site pairs interact only through the short-ranged WCA potential. (a) Regular hexagon. (b) $60^\circ$-$120^\circ$ rhombus. (c) Elongated hexagon obtained by adding one repulsive site to each of two opposite sides of the regular hexagon. (d) Rhombus with a $100^\circ$ tangential angle on each side. (e) A hybrid comprising half of a regular square and half of a regular hexagon. (f) An irregular pentagon with $120^\circ$ tangential angles. (g) Distorted hexagon with a $100^\circ$ tangential angle on one side and a $120^\circ$ one on the other side. (h) Non-convex elongated hexagon. (i) Dumbbell. (j) Regular octagon without repulsive sites, with its attractive sites arranged in an X-shaped pattern. (k) $120^\circ$-$60^\circ$ rhombus with the color assignment reversed from that in (b). (l) Regular octagon. (m) Regular square with two attractive sites on one side. (n) Regular square with two attractive sites at opposite vertices. (o) Pentagon with a tangential angle of $90^\circ$ on each side. (p) Rectangle with side lengths of 0.98 and 1.7, retaining the color assignment in (m) but with a smaller repulsive core and a larger separation between the attractive sites.

We first investigate whether each monomer design based on our rules can self-assemble into a kagome structure. As a symmetric monomer, the regular hexagon in Fig. 2(a), with two symmetrically distributed attractive sites, naturally satisfies our design rules and self-assembles into a kagome superlattice throughout the tested parameter range. The angular criterion constrains only the tangential angle on each side, leaving the repulsive core highly tunable within the size bound. As a result, both a ‘compressed hexagon’ (the $60^\circ$-$120^\circ$ rhombus) in Fig. 2(b) and an elongated hexagon in Fig. 2(c), retaining the tangential angles of the regular hexagon, can assemble into kagome superlattices. A rhombus with two $100^\circ$ tangential angles (Fig. 2(d)) also successfully assembles into a kagome superlattice. Furthermore, the mirror symmetry is found to be unnecessary. Both a hybrid polygon composed of half a regular square and half a regular hexagon (Fig. 2(e)) and an irregular pentagon with $120^\circ$ tangential angles (Fig. 2(f)) spontaneously form kagome superlattices. In addition, the two tangential angles are not required to be equal, as demonstrated by a distorted hexagon in Fig. 2(g), which has a $100^\circ$ angle on one side and a $120^\circ$ angle on the other. Even the non-convex elongated hexagon in Fig. 2(h), satisfying all of our rules, self-assembles into a kagome superlattice, as expected. Nonetheless, this design flexibility is substantially reduced without the distinction between red and blue sites: when all the attractive sites are identical, only the monomers in Fig. 2(a)–(d) can assemble into kagome superlattices, as shown in Fig. S11 in the SI.

We then assess whether each self-assembled kagome superlattice remains thermally stable. The results of MD simulations, initialized from handmade kagome superlattices filling a periodic simulation box at $P = 0$, indicate that all these lattices remain stable over a broad temperature range before melting (see SI). In dilute self-assembly conditions, the attractive contribution to the virial term outweighs the kinetic contribution, giving $P < 0$. Increasing pressure lowers the Gibbs free energy of dense competing phases relative to the kagome superlattice through the smaller $PA$ term, where $A$ is the system area. As a result, the simulation of kagome superlattices at $P = 0$ provides a stringent test of their thermal stability.

Next we show that violations of our design rules usually lead to predictable assembly failures. Neither the dumbbell in Fig. 2(i) nor the regular octagon with an X-shaped arrangement of attractive sites in Fig. 2(j) has a repulsive core, so both permit excessive coordination. Similarly, the 120°-60° rhombus shown in Fig. 2(k) has tangential angles that are too small to exclude extra neighbors. Conversely, tangential angles that are too large yield chain-like structures rather than a stable lattice, as observed for the regular octagon in Fig. 2(l). Finally, the square with both attractive sites on one side, shown in Fig. 2(m), has an oversized repulsive core that would overlap with neighboring cores in a kagome arrangement. The corresponding simulation results are provided in Fig. S12(a)–(e) in the SI.

The remaining three designs probe the 90° critical boundary of the angular criterion. For the square and 90° pentagon shown in Fig. 2(n) and (o), the most stable assembled structure is a square lattice. By contrast, the rectangle in Fig. 2(p) cannot form a square lattice because its repulsive sites would overlap, and instead self-assembles into a kagome superlattice. These results indicate that kagome assembly in these critical cases requires geometrically avoiding the lower-potential-energy square lattice.

The full set of tests supports the geometry-based design rules for monomers with diverse shapes. Notably, the scheme remains simple: its attractive interactions are isotropic, and the monomer shape need bear no obvious resemblance to the target lattice structure. For comparison, we also simulate a patchy colloid composed of a large central sphere and four small attractive patches arranged in an X-shaped pattern on its surface. The central spheres interact through excluded-volume repulsion, whereas the patches interact through short-ranged isotropic attraction. This system assembles into branching chains rather than a kagome superlattice (see Fig. S12(f) in the SI), even though the patch arrangement exactly matches the local kagome geometry. Thus, orientationally selective interactions, realized in existing strategies through complementary surfaces[26], directional bonding[23,24] or facet alignment[25], are indispensable when the target motif is encoded directly in the monomer shape or bonding geometry, whereas geometric selection relies only on isotropic site attractions.

### *Tunable geometry of kagome pores*

With our strategy, the selected arrangement of interaction sites fixes the X-shaped COM motif, while the tangential angles and core size remain independently adjustable, providing substantial freedom to tune pore geometry. Compared with the regular hexagon in Fig. 2(a), the compressed hexagon in Fig. 2(b) fills up the kagome pore with repulsive sites (Fig. 3(a)), whereas the elongated hexagon in Fig. 2(c) enlarges the pore, as shown in Fig. 3(b). Further elongation should therefore produce kagome superlattices with very low packing fractions, for example, by adding ten additional repulsive sites to each elongated side.

The area of a kagome pore increases with the square of the monomer length, so a sufficiently slim monomer can come into and move within a large pore. Our design rules guarantee that the kagome superlattice has the lowest potential energy and is thus the most stable state at $T = 0$. At a finite temperature, however, kagome superlattices with very large pores require a separate thermal-stability check because a monomer inside the pore has greater translational and rotational entropy than one vibrating about a lattice site. Consistent with this expectation, when initialized as handmade kagome superlattices at $P = 0$, both the elongated-hexagon system in Fig. 2(c) and the non-convex polygon system in Fig. 2(h) collapse into dense but disordered solids at temperatures close to the melting point (see SI). An analytical derivation based on the free-energy difference for a single monomer gives the critical monomer length for kagome stability as $l_{\mathrm{c}} \sim \exp((\varepsilon_1 + \varepsilon_2) / k_{\mathrm{B}}T)$, showing that $l_{\mathrm{c}}$ grows exponentially with the ratio of attraction strength to thermal energy (see Methods). Consequently, modestly lowering the temperature dramatically extends the range of stable pore sizes.

Besides pore size, the pore shape is also tunable. As illustrated by the non-convex elongated hexagon in Fig. 2(h), the concave repulsive vertex on each monomer gives the pore a shape reminiscent of a Reuleaux triangle, as shown in Fig. 3(c). Each pore is formed by three left halves of the surrounding repulsive regions and three right halves arranged alternately, so its shape always retains threefold symmetry. Importantly, tuning the pore geometry does not affect the topology of the COM arrangement, which remains that of a standard kagome superlattice, as shown in Fig. 3(d)–(f).

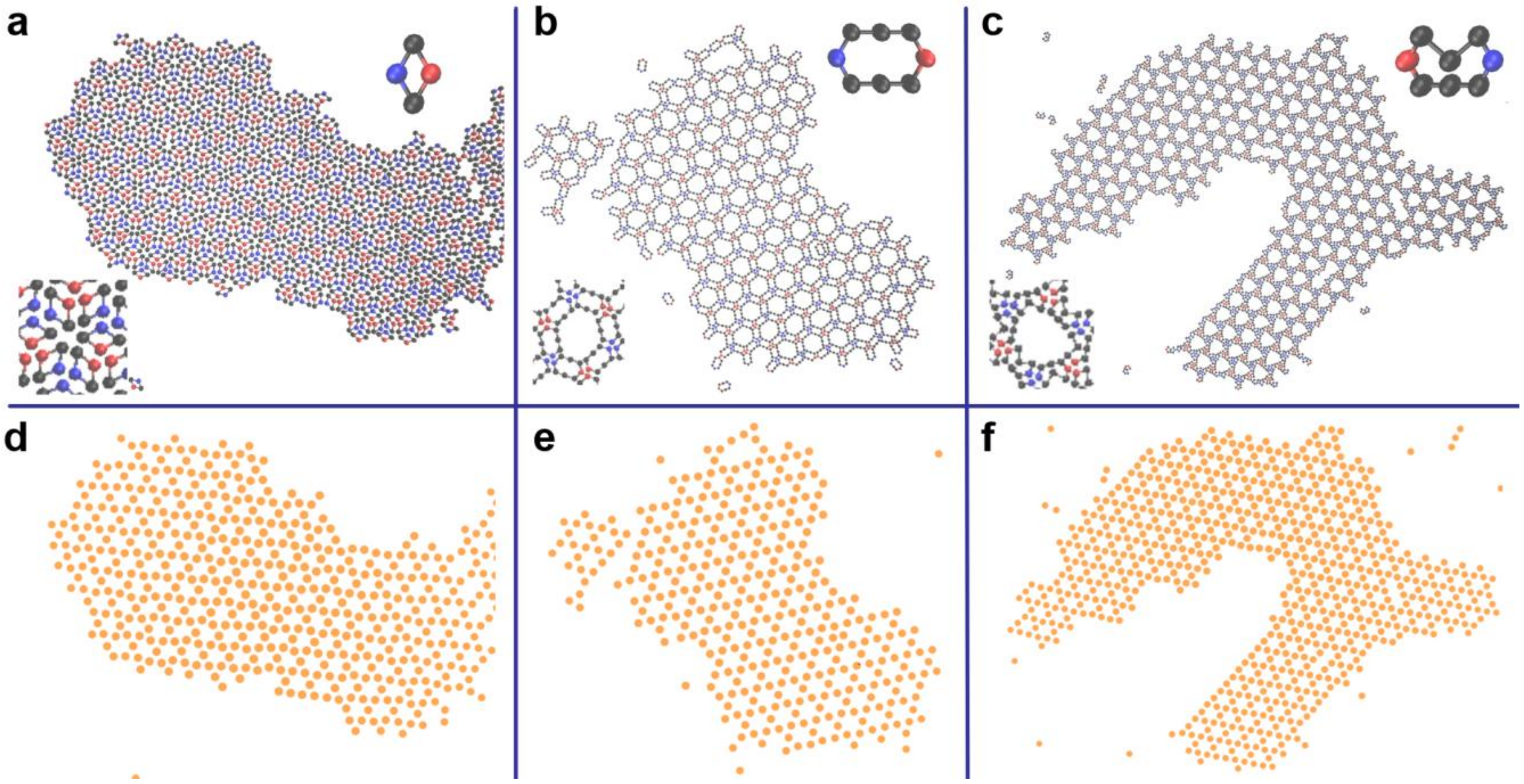

Fig. 3 Pore geometry of kagome superlattices. Panels (a) – (c) show monomer-resolved pore structures, whereas panels (d) – (f) show the corresponding COM arrangements. In all three cases, the COMs form the same kagome superlattice. In panels (a) – (c), the upper-right insets depict the monomers, and the lower-left insets show the corresponding pore morphologies.

## ***Assembly pathway without kinetic trapping***

The preceding results establish that the target lattice self-assembles, but do not reveal the pathway by which it forms. From the viewpoint of kinetics, long-lived intermediates can slow down the assembly process or even trap the system in a metastable state[44,45]. We therefore examine how kagome order develops from an initially dispersed state.

As shown in Fig. 4(a), during the initial diffusive stage, monomers meet one another and form only a few X-shaped nodes consistent with the final lattice, alongside many transient chain-like configurations. These chains are highly unstable and flexible because each attractive-site contact allows the two bonded monomers to rotate relative to one another through a zero-energy mode. Subsequently, some chains rapidly dissociate, whereas others bind a third monomer and relax into a stable X-shaped motif (Fig. 4(b)). The perfect match between this locally stable motif and the global lattice allows the X-shaped nodes to serve as nuclei for kagome domains, which directly grow through the addition of isolated monomers (Figs. 4(c) and (d)).

Once most monomers have been incorporated into small kagome domains, further coarsening proceeds through the Brownian coalescence of clusters[46], as shown in Fig. 4(e), where different clusters diffuse and merge upon encounter. Because the cluster diffusion coefficient decreases algebraically with cluster size[47], this diffusion-limited process becomes extremely slow, and a single-domain kagome superlattice cannot be reached within the simulated timescale of $3 \times 10^8$ steps.

The time evolution of the assembly yield shown in Fig. 4(f) quantitatively resolves the above two kinetic regimes: an initial rapid rise in yield as kagome domains nucleate and grow, followed by a much slower increase governed by Brownian coalescence. The almost monotonic increase of yield verifies that the system reaches the target lattice without precedingly forming a metastable structure. Only the regular-hexagon case is shown in Fig. 4, and all other successful monomer designs follow the same pathway (see SI).

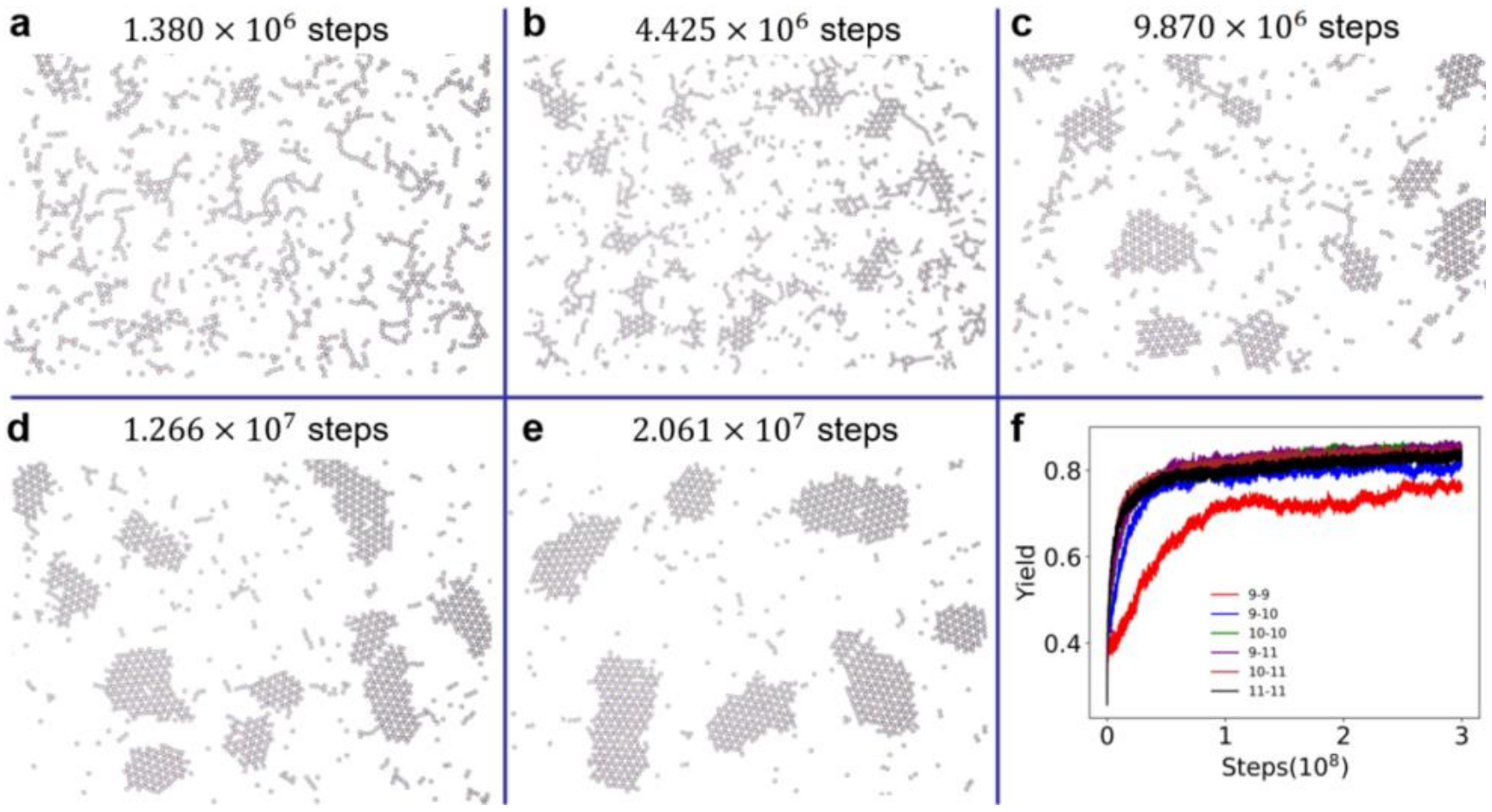

Fig. 4 Self-assembly of regular-hexagon monomers with $\varepsilon_1 = 9$ and $\varepsilon_2 = 10$. (a) – (e) show snapshots from a single MD trajectory. The corresponding MD steps are shown at the top of each panel. (f) Time evolution of the self-assembly yield with different attraction strengths. Different curves are labeled in the form of $(\varepsilon_1, \varepsilon_2)$.

## ***Discussion and outlook***

We establish a systematic and controllable strategy for robust kagome self-assembly based on a geometric selection scheme derived from the local lattice structure. Isotropic attraction between attractive sites stabilizes the X-shaped local coordination, and their arrangement on each monomer links these units into an extended kagome superlattice. Because the resulting design rules are expressed as inequalities, they provide broad tolerances in monomer geometry. The MD simulations verify the design rules across 16 ball-stick polygons, including successful, failed, and critical cases. The assembled kagome superlattices remain stable over a large range of temperature, and monomer geometry independently controls kagome pore size and shape. Moreover, assembly proceeds directly without being trapped in metastable states. Taken together, these results suggest that the geometric selection scheme provides a simple and transferable alternative to case-specific solutions for kagome assembly.

Previous methods have utilized certain geometric principles, such as frustration[45,48–51] and duality[52], to guide the assembly of complex structures. Our scheme instead designs individual building blocks so that their interactions favor local packing modes matching the target geometry. More generally, the same local-to-global construction can be extended beyond kagome to structures whose lattice sites share a uniform local environment.

The combination of monomer geometry and attractive interactions incorporated in our scheme may be realized in physical systems spanning several length scales. For instance, organic molecular crystals[53] and metal-organic frameworks[54] provide two candidate platforms at the nanoscale. In both systems, rigid structural motifs can define the effective building-block geometry, and chemically distinct binding sites can provide selective attraction. At length scales of 10 – 100 nm, DNA origami[55,56] permits independent control over scaffold geometry and sticky-end identity. At micrometer scales and above, colloidal clusters formed by binding several large colloids around a small central glue particle[57–59], as well as directly fabricated particle clusters[60], can approximate the same architecture. Although their microscopic interactions differ, these platforms can in principle reproduce the essential ingredients of our model by combining two attractive sites with a repulsive core in a fixed monomer shape, making the proposed platforms concrete candidates for realizing geometry-selected kagome superlattices.

# Methods

## ***The ball-stick polygon model and initial configurations***

Each ball-stick polygon consists of attractive and repulsive sites. Pairs of like-colored attractive sites interact through a truncated-and-energy-shifted 12-6 LJ potential with $r_c = 1.7$. All pairs involving a repulsive site interact through a WCA potential, obtained by truncating and shifting the 12-6 LJ potential at $r_c = \sqrt[6]{2}$. Differently colored attractive sites also interact through the WCA potential. The interaction strengths of the red-red and blue-blue attractive-site pairs are denoted by $\varepsilon_1$ and $\varepsilon_2$, respectively. With a weak attraction, the monomers do not aggregate, whereas excessively strong attraction produces gel-like arrested aggregates. We therefore use intermediate attraction strengths that retain some bond reversibility during crystal growth. We verify that the kagome assembly remains stable when the two attraction strengths, $\varepsilon_1$ and $\varepsilon_2$, are equal or differ moderately. All repulsive interactions use the same energy scale of $\frac{\varepsilon_1 + \varepsilon_2}{2}$. Adjacent sites within the same monomer are connected by harmonic bond-stretching and angle-bending potentials, $\frac{1}{2}k(d - d_0)^2$ and $\frac{1}{2}k(\phi - \phi_0)^2$, where $d_0$ and $\phi_0$ are the equilibrium bond length and bond angle, respectively, and $k = 9000$ for both potentials. All quantities are reported in reduced units, with the site diameter $\sigma = 1$ defining the unit of length and $k_\mathrm{B}T = 1$ defining the unit of energy. The reported attraction strengths $\varepsilon_1$ and $\varepsilon_2$ therefore represent their ratios to thermal energy, and increasing attraction strength corresponds to decreasing the reduced temperature $k_\mathrm{B}T / \varepsilon$. The detailed values of $\varepsilon_1$, $\varepsilon_2$, $d_0$, and $\phi_0$ for the systems considered in this work are listed in the SI.

For self-assembly simulations, $N = 2500$ monomers are initially placed on a dilute square lattice with the same body orientation. The monomers do not interact with each other since the lattice spacing exceeds the largest pair-potential cutoff. Simulations with randomized initial monomer orientations also produce kagome superlattices for all eight successful designs (see Fig. S10 in the SI). For different monomer shapes, the initial lattice spacing is adjusted to maintain an approximately constant area fraction, $\rho = \frac{NA}{L^2} \approx 0.078$, where $A$ is the geometric area enclosed by the polygonal contour and $L$ is the side length of the square simulation box. For thermal-stability tests, we manually construct a kagome superlattice containing $N = 4200$ monomers. The intra- and inter-unit-cell spacings are set to the values measured from the corresponding self-assembled structures.

### ***MD simulations***

All MD simulations are performed with LAMMPS[61], and the trajectories are visualized with VMD[62]. For the self-assembly simulations, all monomers are confined to a finite domain by fixed, specularly reflecting walls. This boundary condition provides a simple representation of the environment of a finite experimental system. Upon collision, the velocity component normal to the wall is reversed. The temperature is controlled using Langevin dynamics in the $NVT$ ensemble. Simulations initialized from kagome superlattices apply periodic boundary conditions and an anisotropic isotension-isothermal ensemble[63]. Temperature is controlled by a Nosé-Hoover thermostat[64,65], and the in-plane stresses are controlled independently by a Nosé-Hoover barostat[66–68]. Independent fluctuations of the in-plane box dimensions allow the simulation cell to relax to the crystal structure and accommodate solid-solid transitions[63]. The standard velocity-Verlet algorithm is used for the Langevin simulations, whereas the Nosé-Hoover equations are integrated using the time-reversible, measure-preserving Verlet scheme[69] implemented in LAMMPS. A time step of 0.005 is used throughout. Self-assembly simulations are run for $3 \times 10^8$ steps, whereas thermal-stability simulations typically comprise $1.2 \times 10^7$ equilibration steps followed by $1.2 \times 10^7$ production steps. Thermal-stability simulations performed near the melting point or the point at which the kagome superlattice collapses into a disordered structure are extended to $2 \times 10^7$ equilibration steps and $2 \times 10^7$ production steps.

### ***Quantitative characterization of the kagome superlattice***

Because the four nearest-neighbor directions around a kagome site are 60°, 120°, 240°, and 300°, we can define a sixfold bond-orientational order parameter residing on the COM of a central monomer by using the COMs of its four nearest neighbors, i.e., $|\Psi_6^4| = \frac{1}{N}\sum_{j=1}^{N}|\frac{1}{4}\sum_{k=1}^{4}e^{i6\varphi_{jk}}|$, where $k$ runs over the four nearest neighbors of monomer $j$ and $\varphi_{jk}$ is the angle between the corresponding COM-COM bond and the $x$-axis. The modulus is taken before averaging over monomers because differently oriented domains have different phases; direct averaging of the complex order parameter would therefore lead to cancellation. For all the considered designs, the principal competing state is the square lattice, identified through $|\Psi_4^4| = \frac{1}{N}\sum_{j=1}^{N}|\frac{1}{4}\sum_{k=1}^{4}e^{i4\varphi_{jk}}|$. We then classify monomers according to the following three types of local environment observed in these simulations: monomers with $|\Psi_6^4| > 0.4$ and $|\Psi_6^4| > |\Psi_4^4|$ belong to the kagome superlattice, monomers with $|\Psi_4^4| > 0.4$ and $|\Psi_4^4| > |\Psi_6^4|$ belong to the square lattice, and all others are in a disordered state. The self-assembly yield is defined as the fraction of monomers belonging to the kagome superlattice. The COM of each monomer and the bond-orientational order parameter are computed by LAMMPS[61].

### ***Analytical calculation of thermal stability***

For sufficiently slim polygons, a monomer can access substantially more free area inside a large pore than when localized at a lattice site. At a finite temperature, the resulting entropy gain may destabilize the kagome superlattice in favor of a dense disordered state. To estimate the onset of this instability, we calculate the single-monomer free-energy difference between localization at a lattice site and free motion within the pore. The rotational entropy difference between these two states is $\Delta S_{\text{rot}} = k_{\text{B}} \ln \frac{\Delta\theta_{\text{pore}}}{\Delta\theta_{\text{lattice}}}$, where $\Delta\theta_{\text{lattice}}$ is the amplitude of rotational fluctuations about the ideal lattice orientation in a standard kagome superlattice. Since $\Delta\theta_{\text{pore}}$ cannot exceed $2\pi$, there is always $\Delta S_{\text{rot}} \leq k_{\text{B}} \ln \frac{2\pi}{\Delta\theta_{\text{lattice}}}$. The translational entropy difference is $\Delta S_{\text{trans}} = k_{\text{B}} \ln \frac{A_{\text{pore}}}{a_{\text{vib}}^2}$, where $a_{\text{vib}}$ is the amplitude of positional fluctuations about a lattice site and $A_{\text{pore}}$ is the area accessible to the COM of a monomer moving within the pore. Removing one monomer from the kagome superlattice breaks two attractive contacts for each attractive site, which leads to an energy loss of $2(\varepsilon_1 + \varepsilon_2)$ in total. At the transition, the energetic penalty for losing attractive contacts balances the entropy gain: $\Delta F = \Delta E - T\Delta S \approx 2(\varepsilon_1 + \varepsilon_2) - T\Delta S_{\text{trans}} = 0$. Although both rotational and translational entropy gains contribute to destabilizing the lattice, the translational contribution dominates for sufficiently large pores because it increases with pore area, whereas the rotational contribution remains bounded in the present estimate. Then for very slim monomers, solving this relation gives the critical pore area $A_{\text{pore}}^{\text{c}} = a_{\text{vib}}^2 \exp(2(\varepsilon_1 + \varepsilon_2) / k_{\text{B}}T)$. Because the pore area scales with the square of the monomer length, the critical monomer length for kagome stability scales as $\sim \exp((\varepsilon_1 + \varepsilon_2) / k_{\text{B}}T)$.

## Data Availability

The data that support the findings of this study are available from the corresponding author upon reasonable request.

## Acknowledgments

The computations of this work were conducted on the HPC clusters at Sugon-Wuzhen, Sugon-Xi’an and ITP-CAS.

**Funding:**
National Natural Science Foundation of China (Nos. 12574236, 12447101).

## Author contributions:

R.Z. and Y.W. designed the research. R.Z. performed simulations and analyzed the data under the supervision of Y.W. R.Z. and Y.W. discussed the results and wrote the paper.

## Competing interests:

All authors declare that they have no competing interests.

## Supplementary Materials

**The PDF file includes:**
Supplementary Text
Sections S1 to S4
Table S1
Figs. S1 to S13

# Supplementary Information for
# Robust kagome superlattice self-assembly via geometric selection

Ruijian Zhu[1,2] and Yanting Wang[1,2,3]*

[1] Institute of Theoretical Physics, Chinese Academy of Sciences, 55 East Zhongguancun Road, P. O. Box 2735, Beijing 100190, China

[2] School of Physical Sciences, University of Chinese Academy of Sciences, 19A Yuquan Road, Beijing 100049, China

[3] State Key Laboratory of Surface Physics and Department of Physics, Fudan University, Shanghai 200433, China

* wangyt@itp.ac.cn

**Contents:**

# Supplementary Text

## S1. Geometric non-overlap within a kagome pore

In this section, we will provide a detailed discussion on the mathematical expression of the non-overlap requirement as illustrated in Fig. 1(e). For each of the six monomers surrounding the hexagonal pore, the line connecting the two attractive sites divides its repulsive core into two portions, one of which enters the pore. The six contributions therefore consist of three left and three right portions arranged alternately. For simplicity, we consider the polygonal shapes and neglect the radii of the sites. A finite attractive-site radius keeps neighboring attractive sites from different monomers a finite distance apart and thus enlarges the pore. At the same time, the finite radii of the repulsive sites increase the separation required to avoid their overlap. These two effects compensate for one another, so their combined effect can be approximately regarded as rescaling the lengths in the geometric construction, without changing the non-overlap criterion.

We first consider a convex core that is mirror-symmetric about the line joining the two attractive sites. Under the $(90°, 120°]$ tangential-angle condition in the main text, the angle on either side of this line cannot exceed 60°. As illustrated in Fig. S1(a), connecting the center of the hexagonal pore to its six vertices divides the pore into six equilateral triangles. Since the core is convex and half of each tangential angle is no larger than 60°, the portion entering the pore must be constrained inside one of the equilateral triangles. Consequently, the six core portions occupy separate triangles and cannot overlap. The six portions fill the pore completely when each is an equilateral triangle, corresponding to the 60°–120° rhombus in Fig. 3(a), whereas smaller cores leave free space.

A natural attempt to extend the above result to asymmetric cores is to impose two bounds on the core size: (1) Every point of the repulsive core should lie within a distance $\sqrt{3}l/2$ of the midpoint of the attractive-site line; (2) The total area of its two portions, i.e., a complete repulsive core, should not exceed $\sqrt{3}l^2/2$, where $l$ is the attractive-site separation. These bounds equal the maximum distance from the midpoint and the total area of the 60°–120° rhombus described above. All the tested successful monomers in Fig. 2 satisfy these conditions. However, satisfying these bounds does not always guarantee non-overlap, even for convex polygons. To show that they are insufficient, we explicitly construct an asymmetric pentagon shown in Fig. S1(b). Starting from the red site and proceeding counterclockwise as drawn, the five vertices are $(-l/2, 0)$, $(0, -l/5)$, $(l/2, 0)$, $(l/5, h)$ and $(-l/5, h)$, where $h = (\sqrt{3}/2 - 1/20)l$ and the coordinate origin is at the center of the ‘dumbbell’. The corresponding interior angles are approximately 91.62°, 136.40°, 91.62°, 110.18° and 110.18°, and the successive side lengths are $0.54l$, $0.54l$, $0.87l$, $0.40l$ and $0.87l$. The total area is $0.67l^2$, below $\sqrt{3}l^2/2 \approx 0.87l^2$, and the maximum distance from the midpoint is $0.84l$, smaller than $\sqrt{3}l/2 \approx 0.87l$. Nevertheless, when six copies surround the pore in the head-to-head and tail-to-tail arrangement, the larger portions of two next-nearest cores overlap over the red region in Fig. S1(c). The smaller portions leave unused space elsewhere, which cannot compensate for this local overlap.

On the other hand, the non-overlap is guaranteed if we draw an equilateral triangle on each side of the line connecting the two attractive sites and require the entire core to remain inside the resulting 120°–60° rhombus, $R_l$. The two attractive sites occupy its 120° corners, and their separation $l$ is the shorter diagonal. The dashed outline in Fig. S1(d) illustrates this construction. If the core fits inside this outline, either of its portions fits inside one equilateral triangle. When six monomers surround a pore, these triangles form the six separate regions shown in Fig. S1(a), so the core portions cannot overlap.

Mathematically, taking the midpoint of the attractive-site line as the origin, with $x$ along this line and $y$ perpendicular to it, every point $(x, y)$ of the core must satisfy

$$\sqrt{3}\,|x| + |y| \leq \frac{\sqrt{3}}{2} l .$$

However, Fig. S1(d) shows that this criterion is not necessary, since it excludes the irregular pentagon that successfully self-assembles in Fig. 2(f). For the marked vertices $P$, $\sqrt{3}\,|x_P| + |y_P| = 2.04$ exceeds the rhombus boundary value $\sqrt{3}l/2 = 1.67$, placing $P$ outside $R_l$. Nevertheless, a simple geometric construction with six copies arranged around a kagome pore shows that their repulsive core portions actually do not overlap.

## S2. Monomer geometry

The intermolecular potentials and simulation protocols are specified in Methods. Here we provide more details on the equilibrium bond lengths and angles used to construct the individual ball-stick monomers in Fig. 2.

Within a given monomer, the equilibrium bond lengths and bond angles need not be identical. We therefore number the sites 1, 2, ..., $n$ counterclockwise, starting at the red attractive site and following the monomer orientation shown in Fig. 2. Bond $i$ connects sites $i$ and $i + 1$, and angle $i$ is the angle at site $i$ between the bonds to sites $i - 1$ and $i + 1$. The indexing is cyclic, with site 0 identified with site $n$ and site $n + 1$ with site 1. Table S1 lists the equilibrium values of all the bonds and angles for each monomer in this order, using the reduced length units defined in Methods and angles in degrees. The dumbbell in Fig. 2(*i*) is the exception, with only one bond and no bond angle.

## S3. Assembly pathways and thermal stability

To examine the thermal stability reported in the main text, we perform MD simulations of handmade kagome superlattices at $P = 0$ and $k_{\mathrm{B}}T = 1$. In these simulations, we use a common attraction strength $\varepsilon_1 = \varepsilon_2 = \varepsilon$ for convenience and decrease $\varepsilon$ corresponding to increasing the reduced temperature. For the regular-hexagon system, the potential energy per monomer $E_{\mathrm{p}}$ is lower and the order parameter $|\Psi_6^4|$ remains high at stronger attraction, manifesting an ordered kagome superlattice state. As $\varepsilon$ decreases, $E_{\mathrm{p}}$ abruptly increases and $|\Psi_6^4|$ drops to nearly zero over the same narrow interval. The coincident discontinuous changes shown in Fig. S2 evidence a first-order melting transition from crystal to liquid.

We next examine the other successful monomers. The assembly trajectories are shown in panels (a)–(d) of Figs. S3–S9. All of these systems follow the same kinetic pathway as the regular-hexagon system discussed in the main text. The corresponding yield curves are shown in panel (e) of Figs. S3, S4 and S9 and panel (f) of Figs. S5–S8. Their high final values confirm robust kagome assembly over the tested attraction strengths. Moreover, the rapid initial rise followed by slower growth resolves the same two stages as in the regular-hexagon system, and the almost monotonic increase, together with the snapshots, confirms that there are no competing intermediate states.

For the 100° rhombus (Fig. 2(d)), square–hexagon hybrid (Fig. 2(e)), irregular pentagon (Fig. 2(f)) and asymmetric hexagon (Fig. 2(g)), the monomer centers of mass (COMs) in panel (e) of Figs. S5–S8 manifest that the assembled structures are kagome superlattices despite their different pore shapes. In particular, Fig. S7(e) confirms successful assembly for the irregular pentagon discussed in Section S1, even though its core is not contained in $R_l$.

We apply the same thermal-stability test to these structures. For the two rhombuses and the three asymmetric polygons above, both $E_{\mathrm{p}}$ and $|\Psi_6^4|$ change abruptly together as attraction weakens in each system (Figs. S3(f) and S5(g)–S8(g)), demonstrating a first-order melting transition analogous to that in Fig. S2.

The elongated hexagon and its non-convex counterpart differ from the preceding designs in their behavior close to melting. In the thermal-stability tests, the handmade lattices retain regular pore arrays at $\varepsilon = 3.5$ and 6.0, respectively (Figs. S4(f) and S9(f)). Weakening the attraction produces locally collapsed regions beside intact kagome domains (Figs. S4(g) and S9(g)), and further weakening causes most of each lattice to collapse into a dense disordered structure (Figs. S4(h) and S9(h)). As discussed in the main text, this collapse occurs because the greater entropy of a monomer moving within a large pore can outweigh the energetic cost of leaving its lattice site near melting. By contrast, such collapse is rarely observed in our self-assembly simulations.

We also test whether the initial distribution of monomer body orientations has an effect on the final assembly structures. Unlike the aligned initial body orientations used in the main text, the initial orientations here are randomized, and we perform simulations for all eight successful monomers in Fig. 2(a)–(h). As depicted in Fig. S10(a)–(h), all these polygons still assemble into kagome superlattices. Thus, the assembled order does not rely on initial orientational alignment.

Finally, we show that it is necessary to distinguish the two attractive sites in general. If we make the two attractive sites on each monomer identical, only the three highly symmetric monomers with 120° tangential angles in Fig. 2(a)–(c) can still form perfect kagome superlattices, as evidenced by the center-of-mass arrangements in Fig. S11(a)–(c). For the 100° rhombus, although the assembled structure is still a kagome superlattice, one can already observe several local distortions, which are marked by red circles in Fig. S11(d). Other asymmetric and non-convex designs no longer assemble into kagome superlattices.

## S4. Failed designs and critical cases

We then come to the simulation results of the failed cases shown in Fig. 2(i) – (m), where one of the geometric constraints is violated. Without a repulsive core to limit coordination, both the dumbbell (Fig. 2(i)) and the octagon with X-arranged attractive sites (Fig. 2(j)) form a denser packing structure. As shown in Fig. S12(a), the dumbbell forms a striped phase containing several grain boundaries, with each attractive site in an ordered domain contacting five sites on other monomers, and the octagon forms square lattices as shown in Fig. S12(b). Similarly, the reversed 120°–60° rhombus (Fig. 2(k)) leaves room for additional neighbors and therefore assembles into a square superlattice as depicted in Fig. S12(c). By contrast, the regular octagon with two 135° tangential angles (Fig. 2(l)) cannot accommodate the contacts needed for kagome coordination and instead forms many chains as shown in Fig. S12(d). Each attractive site in the chain configuration has at most one neighbor, so these contacts are unstable under thermal fluctuations and the chains remain flexible and short even at relatively low temperatures. The square with both attractive sites on one edge (Fig. 2(m)) forms disordered aggregates shown in Fig. S12(e) since the repulsive cores would overlap if the monomers were arranged into a kagome superlattice. This can be directly compared with the rectangle in Fig. 2(p), discussed below, whose longer attractive-site separation and narrower core avoid this overlap.

Moreover, Fig. S12(f) shows the assembly of the patchy colloid described in the main text. The four patches form two closely spaced pairs, and the two patch types within each pair attract one another on different colloids. All other interparticle site pairs interact only through short-range excluded-volume repulsion. Although these interaction rules and the X-shaped patch arrangement are compatible with kagome coordination, they also permit head-to-tail contacts. Consequently, the particles predominantly form chains, and the branching junctions required for kagome, such as the one circled in Fig. S12(f), are rarely observed. This result explains why matching the patch positions to the target geometry alone does not select kagome order when the patch attractions are isotropic.

Finally, we examine the three critical cases at the 90° boundary of the angular condition. For the square with attractive sites at opposite vertices in Fig. 2(n), the kagome-yield curves at relatively low temperatures ($(\varepsilon_1, \varepsilon_2)$ = (8, 8), (7, 9), (8, 9) and (9, 9)) decline after an initial rise, while two at relatively high temperatures ($(\varepsilon_1, \varepsilon_2)$ = (7, 7) and (7, 8)) remain high over the simulation time (Fig. S13(a)). To test whether the remaining kagome domains are stable against square ordering, we introduce a small square-lattice region into an assembled kagome structure, as shown in Fig. S13(b). During the subsequent simulation at $(\varepsilon_1, \varepsilon_2)$ = (7, 7), the square region grows at the expense of the kagome domains and eventually replaces them (Fig. S13(c)), demonstrating that the square lattice is still the more stable structure at this temperature. The 90° pentagon in Fig. 2(o) likewise favors square assembly, as evidenced by the increase in the square-lattice yield for all tested attraction strengths (Fig. S13(d)). By contrast, the rectangle in Fig. 2(p) maintains high kagome yields for all the attraction-strength pairs in Fig. S13(e). The competing square arrangement shown in Fig. S13(f) requires the long side of the rectangle to be at least twice as long as the short side to avoid overlap. However, the side lengths here, 1.7 and 0.98, do not satisfy this condition, so this square arrangement is excluded by core repulsion.

**Table S1. Equilibrium bond lengths and bond angles used in the harmonic potentials for the Fig. 2 monomers.**

| Fig. 2 | Bond lengths ($d_{1,2}$, ..., $d_{n,1}$) | Bond angles ($\theta_1$, ..., $\theta_n$) |
| --- | --- | --- |
| (a) | 1.5, 1.5, 1.5, 1.5, 1.5, 1.5 | 120°, 120°, 120°, 120°, 120°, 120° |
| (b) | 1.5, 1.5, 1.5, 1.5 | 120°, 60°, 120°, 60° |
| (c) | 1.5, 1.5, 1.5, 1.5, 1.5, 1.5, 1.5, 1.5 | 120°, 120°, 179.98°[*], 120°, 120°, 120°, 179.98°, 120° |
| (d) | 1.5, 1.5, 1.5, 1.5 | 100°, 80°, 100°, 80° |
| (e) | 1.285, 1.285, 1.285, 1.7, 1.7 | 105°, 120°, 120°, 105°, 90° |
| (f) | 1.065, 1.2, 1.065, 1.5, 1.5 | 120°, 110°, 110°, 120°, 80° |
| (g) | 1.696, 1.5, 1.5, 1.5, 1.5, 1.696 | 100°, 130°, 120°, 120°, 120°, 130° |
| (h) | 1.2, 1.2, 1.2, 1.2, 1.2, 1.6, 1.6, 1.2 | 120°, 120°, 179.98°, 120°, 120°, 79.11°, 98.21°[**], 79.11° |
| (i) | 1.5 | / |
| (j) | 1.5, 1.5, 1.5, 1.5, 1.5, 1.5, 1.5, 1.5 | 135°, 135°, 135°, 135°, 135°, 135°, 135°, 135° |
| (k) | 1.5, 1.5, 1.5, 1.5 | 60°, 120 °, 60°, 120° |
| (l) | 1.5, 1.5, 1.5, 1.5, 1.5, 1.5, 1.5, 1.5 | 135°, 135°, 135°, 135°, 135°, 135°, 135°, 135° |
| (m) | 1.5, 1.5, 1.5, 1.5 | 90°, 90°, 90°, 90° |
| (n) | 1.5, 1.5, 1.5, 1.5 | 90°, 90°, 90°, 90° |
| (o) | 1.299, 1.299, 1.299, 1.5, 1.5 | 90°, 120°, 120°, 90°, 120° |
| (p) | 0.98, 1.7, 0.98, 1.7 | 90°, 90°, 90°, 90° |

[*] For angles that are 180° in the ideal geometry, we use an equilibrium value of 179.98° to improve numerical stability, without any observable change in the monomer shape.

[**] At the concave vertex in Fig. 2(h), the harmonic angle potential in LAMMPS constrains the smaller angle between the two adjacent bonds, which lies outside the polygon, rather than its interior angle greater than 180°. We initialize the monomer in the prescribed non-convex configuration, and the bond and angle constraints maintain this shape throughout the simulation.

# Figures

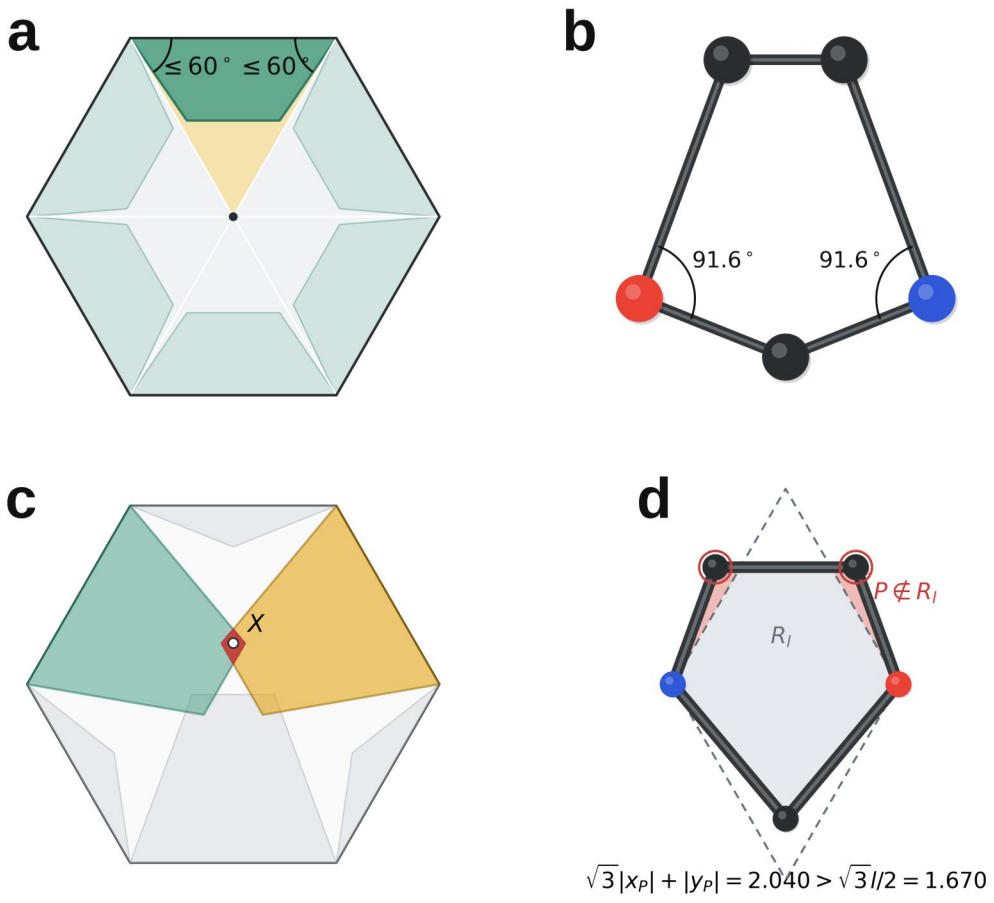

**Fig. S1.** Geometric conditions for non-overlap within a kagome pore. In all monomer-resolved images, site colors follow the convention in Fig. 2 unless otherwise stated. (a) The hexagonal pore is divided into six equilateral triangles. Under the tangential-angle condition, each half of a mirror-symmetric convex core, shown in green, remains within one triangle. The six core portions therefore occupy separate triangles and cannot overlap. (b) An asymmetric convex pentagon with two 91.6° tangential angles satisfies the distance and total-area bounds discussed in Section S1. (c) When six copies of the pentagon in (b) surround a hexagonal pore with head-to-head and tail-to-tail contacts, two next-nearest core portions overlap in the red region. (d) The circled vertices of the irregular pentagon in Fig. 2(f) extend beyond the dashed 120°–60° rhombus $R_l$. Nevertheless, a simple geometric construction shows that six copies can surround a kagome pore without their core portions overlapping, and this monomer successfully self-assembles into a kagome superlattice.

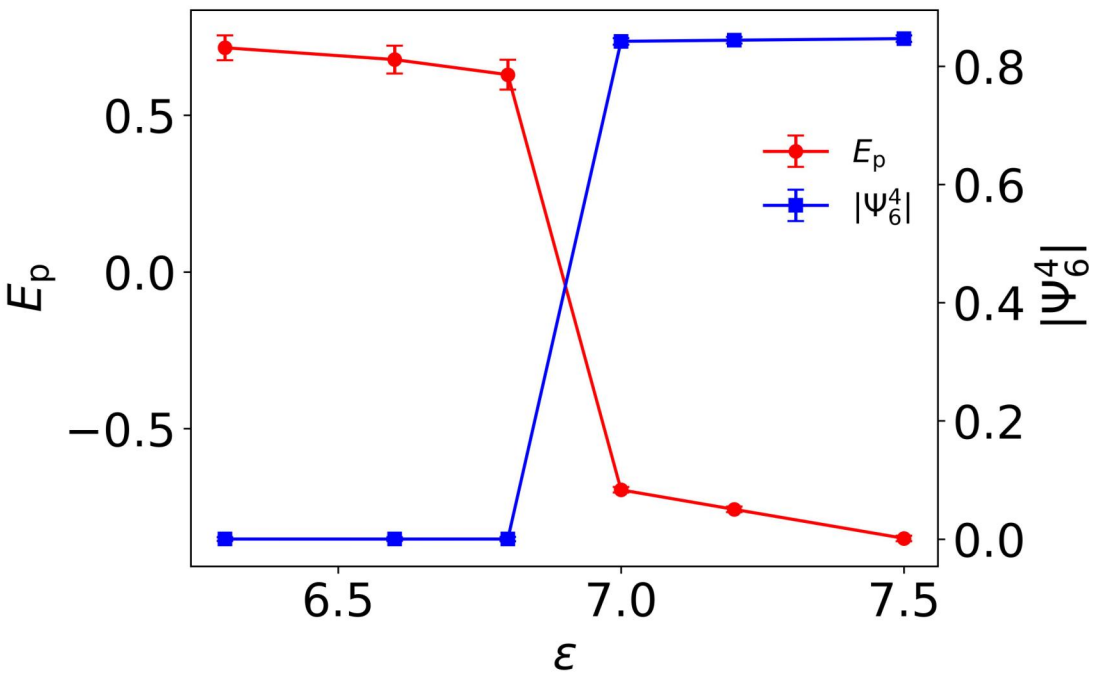

**Fig. S2.** Thermal stability of a handmade kagome superlattice composed of the regular hexagon monomers shown in Fig. 2(a). The thermal-stability tests here and in Figs. S3–S9 start from handmade kagome superlattices at $P = 0$ and $k_\mathrm{B}T = 1$, with varying $\varepsilon_1 = \varepsilon_2 = \varepsilon$. Potential energy per monomer $E_\mathrm{p}$ (red, left axis) and the kagome order parameter $|\Psi_6^4|$ (blue, right axis) are plotted against $\varepsilon$. Symbols represent time averages, and error bars indicate the standard deviations due to thermal fluctuations along the corresponding trajectories. The same axis, symbol and error-bar conventions apply to Fig. S3(f) and panel (g) of Figs. S5 – S8. The coincident discontinuous changes demonstrate a first-order melting transition.

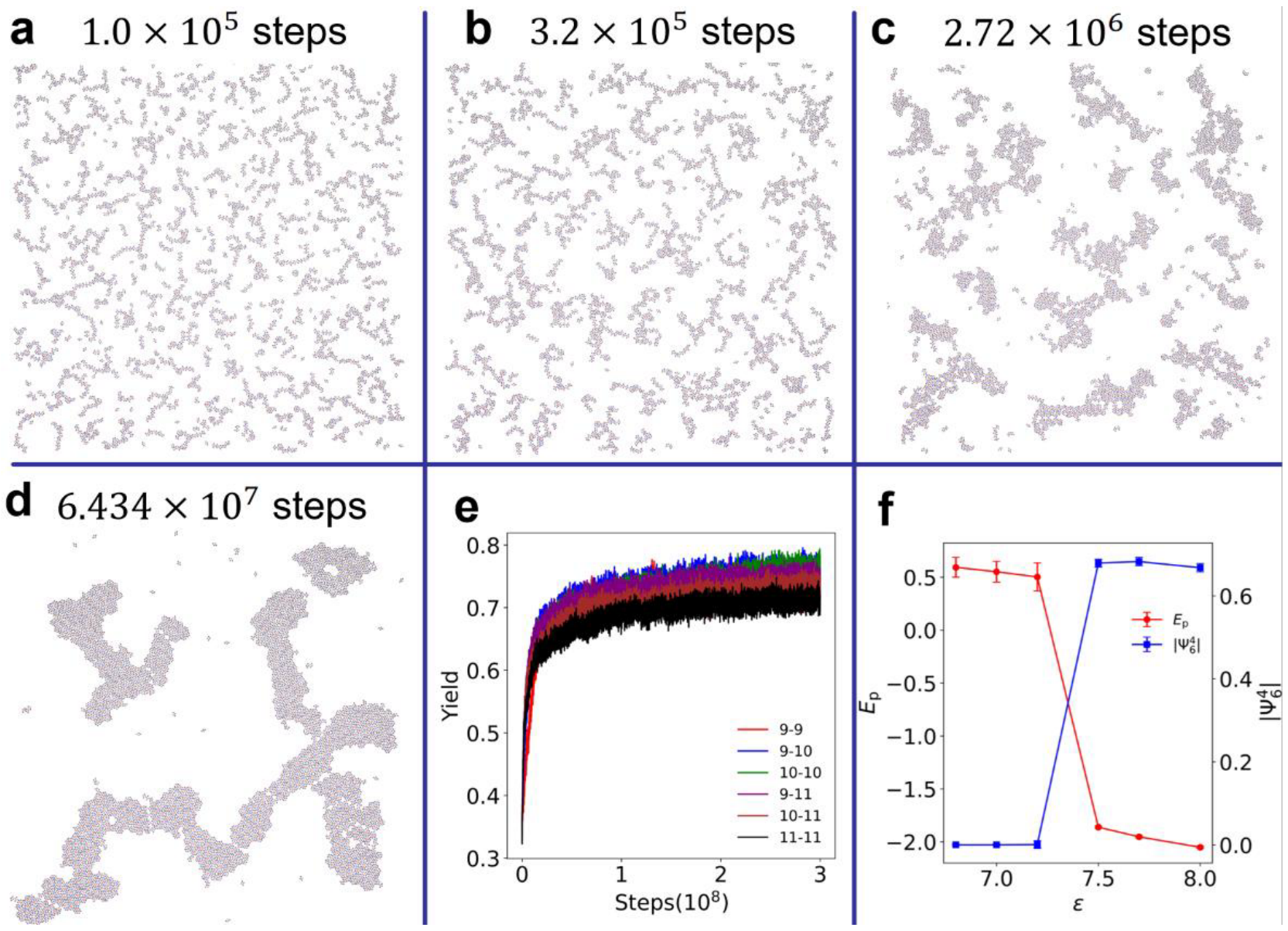

**Fig. S3.** Self-assembly of 60°–120° rhombic monomers in Fig. 2(b) and thermal stability of their kagome superlattices. (a)–(d) Successive assembly snapshots show the same pathway as the regular-hexagon system discussed in the main text and shown in Fig. 4. In this figure and Figs. S4–S9, the MD steps are labeled above the assembly snapshots. (e) Kagome yield versus MD steps. All yield-curve legends in this SI list the attraction-strength pairs in the form $\varepsilon_1 - \varepsilon_2$. All the curves increase almost monotonically with time and reach a high value at the end. (f) $E_\mathrm{p}$ − $\varepsilon$ and $|\Psi_6^4|$ − $\varepsilon$ curves. Their coincident discontinuous changes manifest a first-order melting transition analogous to that in Fig. S2.

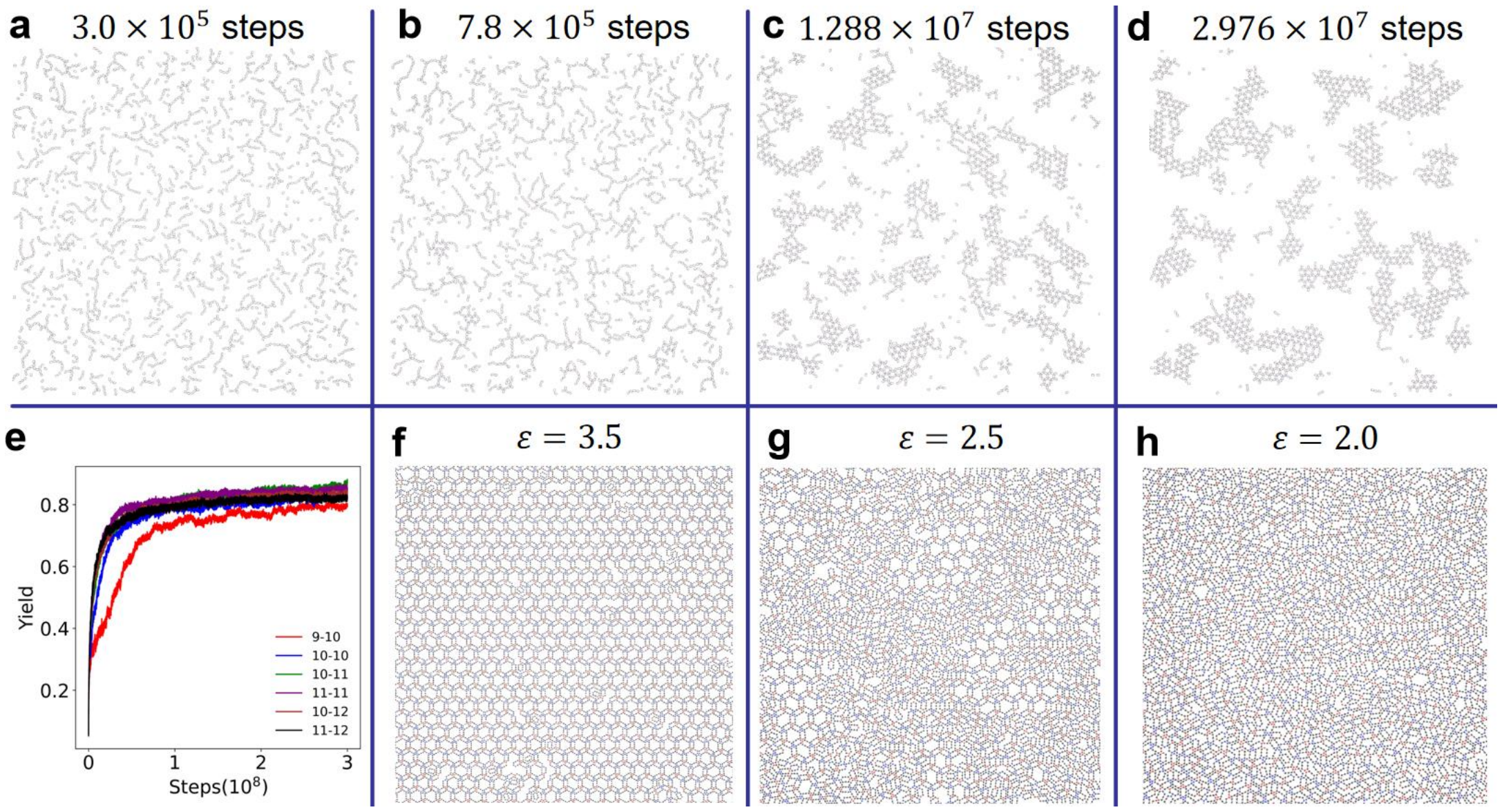

**Fig. S4.** Self-assembly of elongated hexagon monomers in Fig. 2(c) and thermal stability of their kagome superlattices. (a)–(d) Assembly snapshots showing the kinetic pathway. (e) Kagome yield versus MD steps. (f)–(h) Final snapshots from MD simulations initialized with handmade kagome superlattices at $\varepsilon$ = 3.5, 2.5 and 2.0, respectively. As attraction weakens, the regular pore array in (f) partly collapses in (g), and the lattice becomes predominantly dense and disordered in (h).

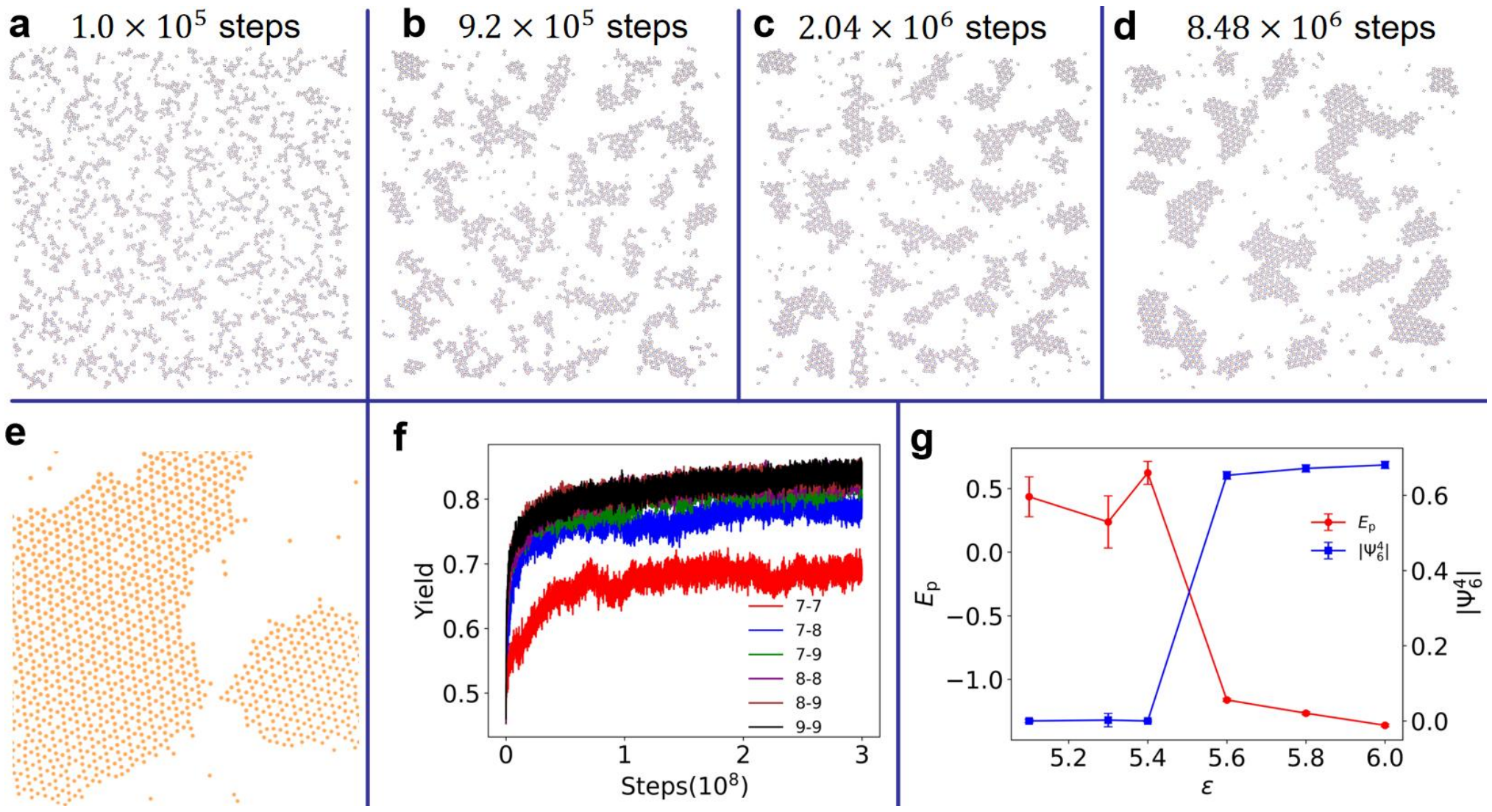

**Fig. S5.** Self-assembly of 100° rhombic monomers in Fig. 2(d) and thermal stability of their kagome superlattices. (a)–(d) Assembly snapshots showing the kinetic pathway. (e) Monomer COMs showing kagome order. Each orange point marks a monomer COM here and in Figs. S6–S8 and S11. (f) Kagome yield versus MD steps. (g) $E_{\mathrm{p}} - \varepsilon$ and $|\Psi_6^4| - \varepsilon$ curves.

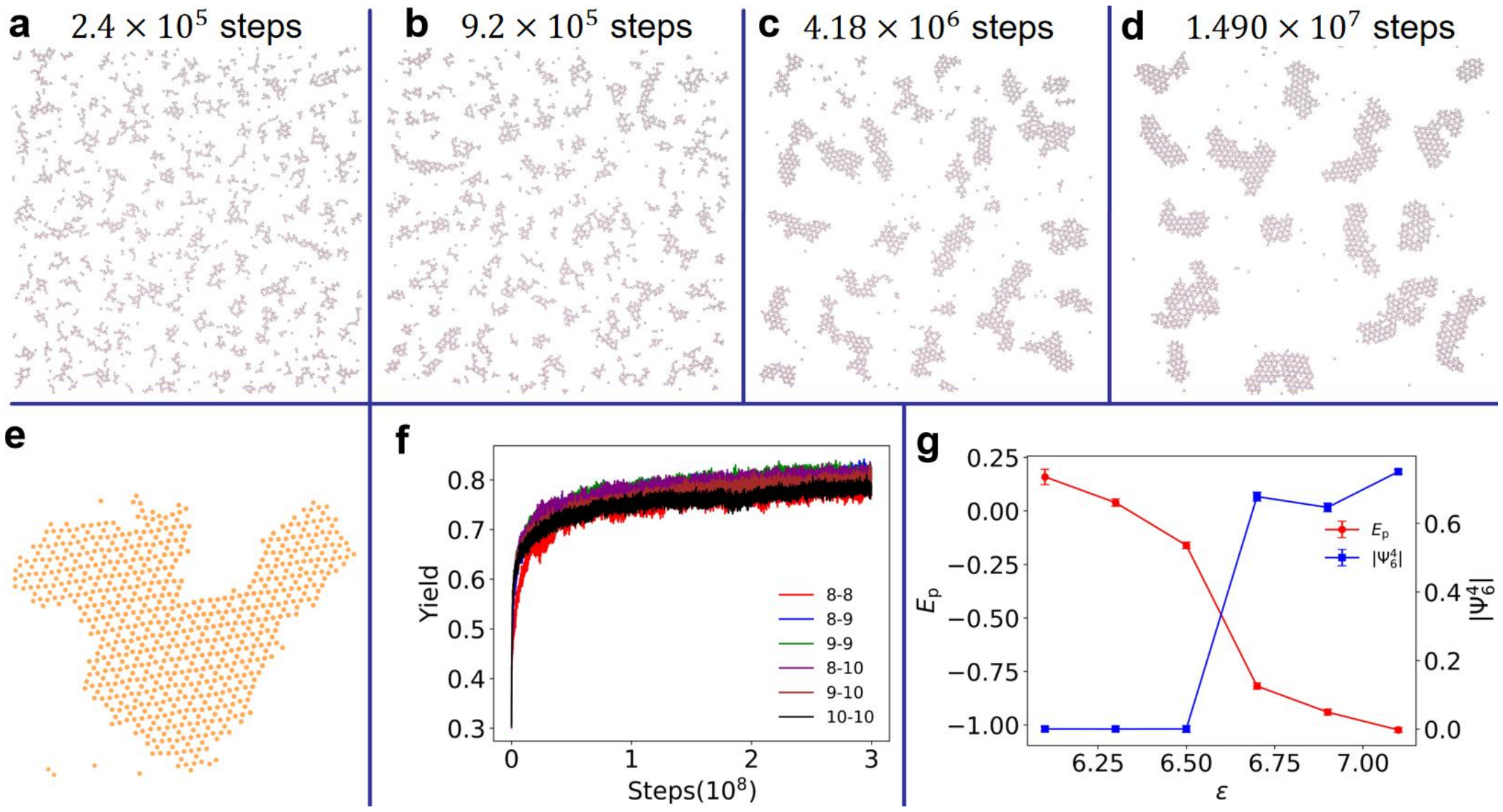

**Fig. S6.** Self-assembly of square–hexagon hybrid monomers in Fig. 2(e) and thermal stability of their kagome superlattices. (a)–(d) Assembly snapshots showing the kinetic pathway. (e) Monomer COMs showing kagome order. (f) Kagome yield versus MD steps. (g) $E_{\mathrm{p}} - \varepsilon$ and $|\Psi_6^4| - \varepsilon$ curves.

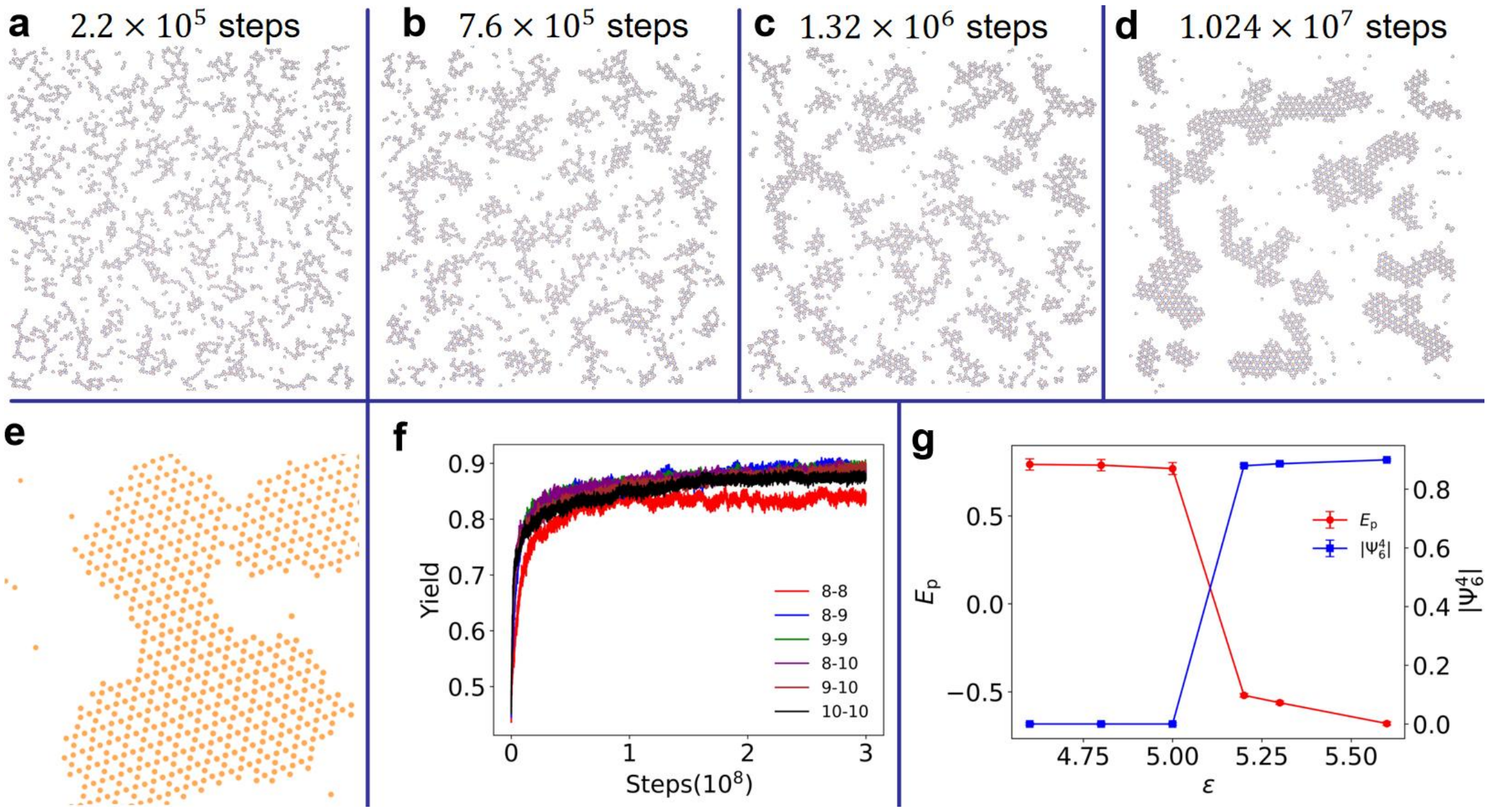

**Fig. S7.** Self-assembly of irregular pentagon monomers in Fig. 2(f) and thermal stability of their kagome superlattices. (a)–(d) Assembly snapshots showing the kinetic pathway. (e) The monomer COMs show kagome order even though two monomer vertices lie outside the rhombus $R_l$, as discussed in Section S1 and Fig. S1(d). (f) Kagome yield versus MD steps. (g) $E_p - \varepsilon$ and $|\Psi_6^4| - \varepsilon$ curves.

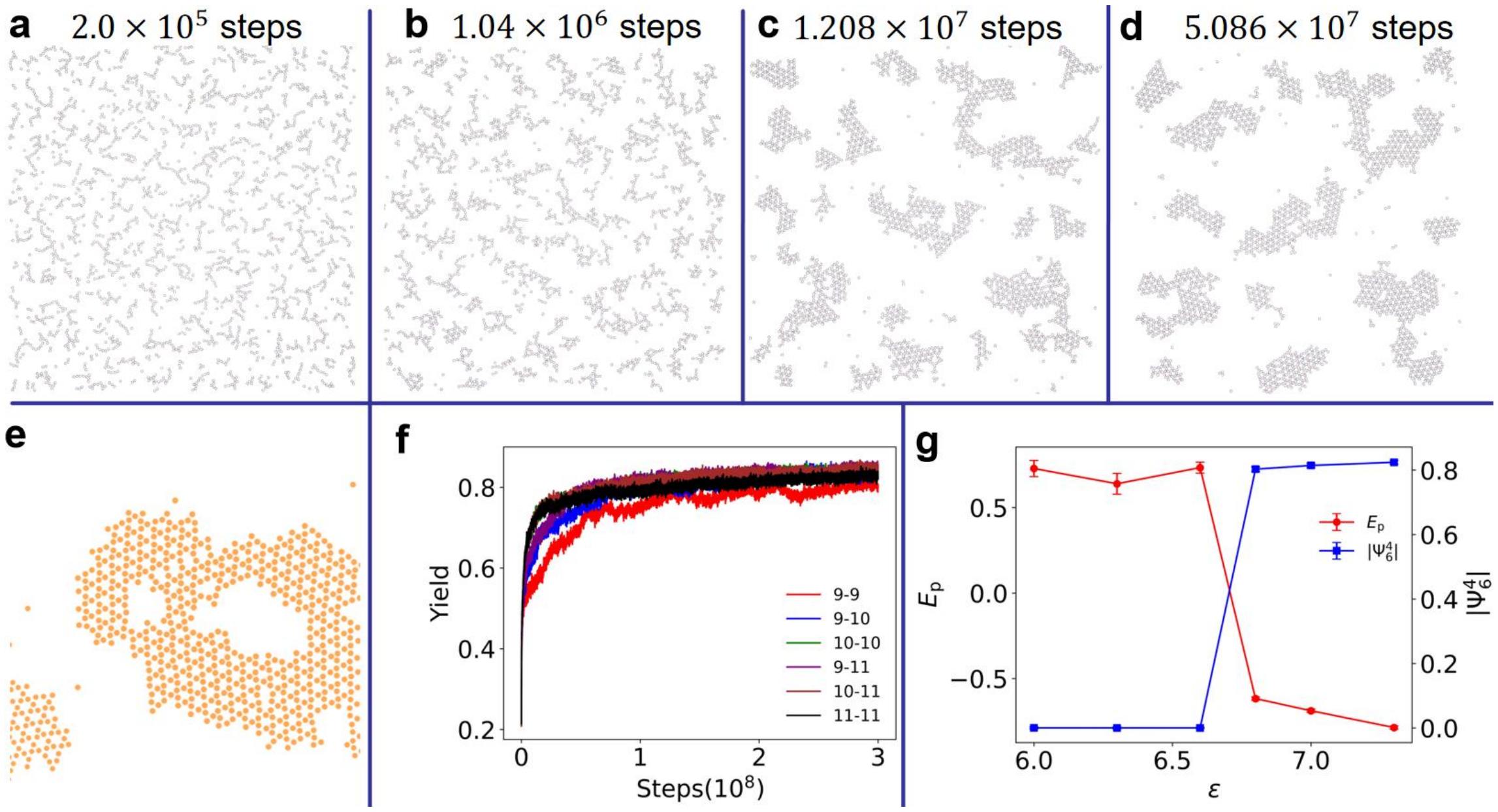

**Fig. S8.** Self-assembly of asymmetric 100°–120° hexagon monomers in Fig. 2(g) and thermal stability of their kagome superlattices. (a)–(d) Assembly snapshots showing the kinetic pathway. (e) Monomer COMs showing kagome order. (f) Kagome yield versus MD steps. (g) $E_p - \varepsilon$ and $|\Psi_6^4| - \varepsilon$ curves.

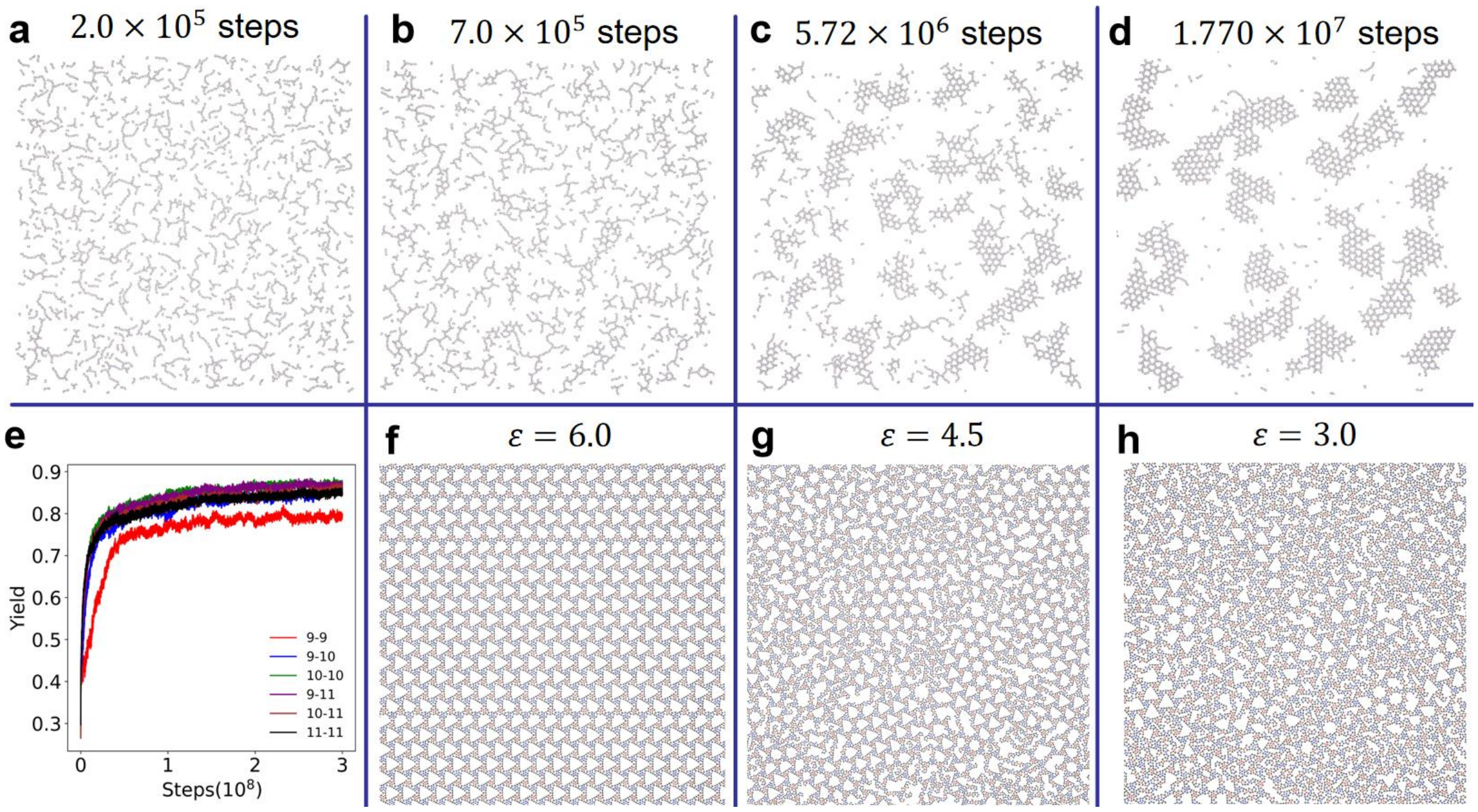

**Fig. S9.** Self-assembly of non-convex elongated hexagon monomers in Fig. 2(h) and thermal stability of their kagome superlattices. (a)–(d) Assembly snapshots and (e) kagome yield, showing the same assembly behavior as in Fig. S4. (f)–(h) Final snapshots from MD simulations initialized with handmade kagome superlattices at $\varepsilon = 6.0$, 4.5 and 3.0, respectively, showing the same near-melting collapse as observed for the elongated hexagon monomers in Fig. S4(f) − (h).

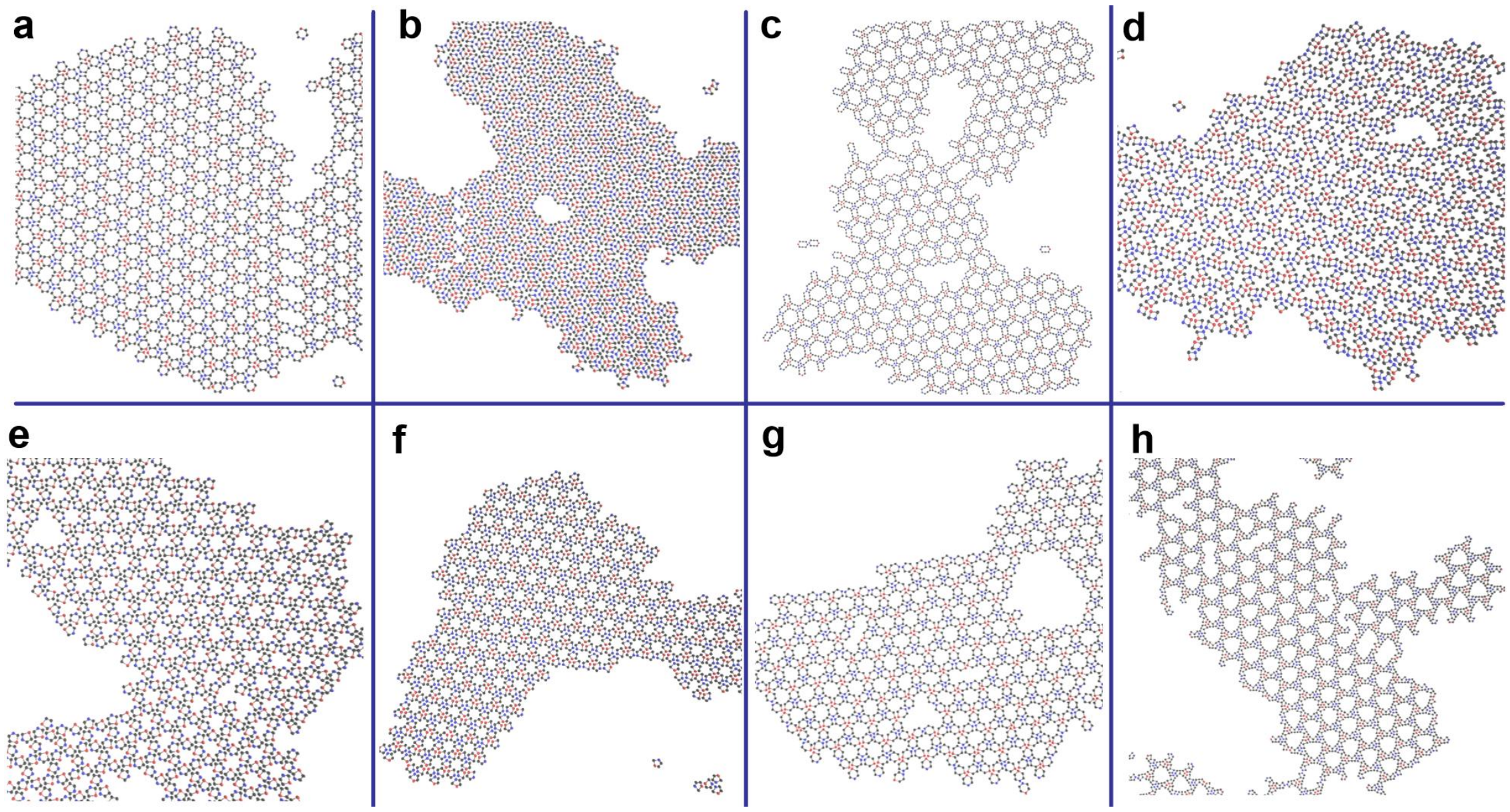

**Fig. S10.** Kagome assembly from monomers with randomized initial orientations. Panels (a)–(h) correspond to the monomers in Fig. 2(a)–(h), respectively. All eight designs still form kagome superlattices, showing that the initial distribution of the body-orientation is irrelevant to the final structure.

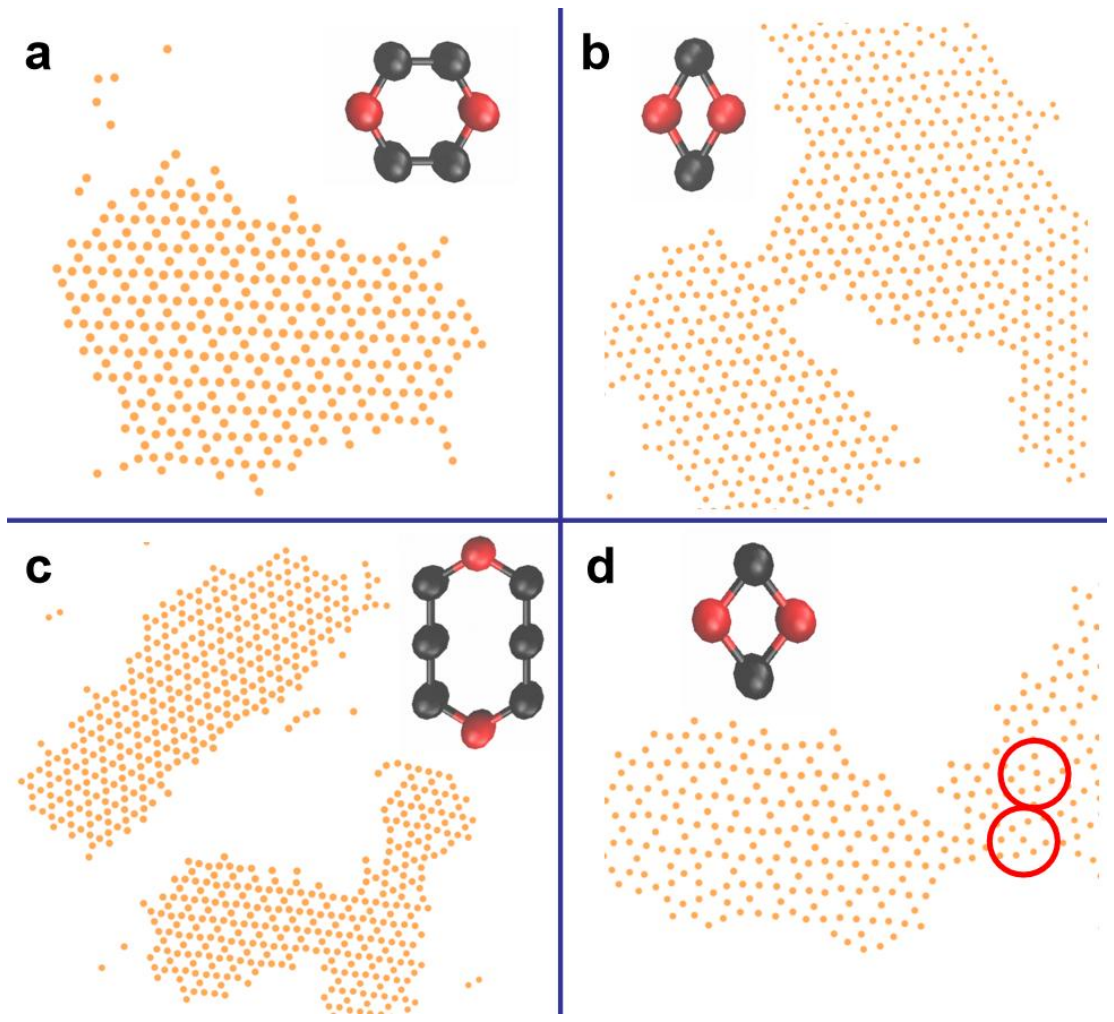

**Fig. S11.** Assembly with two identical attractive sites on each monomer. Panels (a)–(d) correspond to the four highly symmetric monomers in Fig. 2(a)–(d), respectively, and the insets show the monomers with the two originally distinct attractive sites made identical and both colored red. The COMs in (a)–(c) form perfect kagome arrangements, whereas the $100°$ rhombus in (d) exhibits kagome order with several local distortions, two of which are marked by red circles.

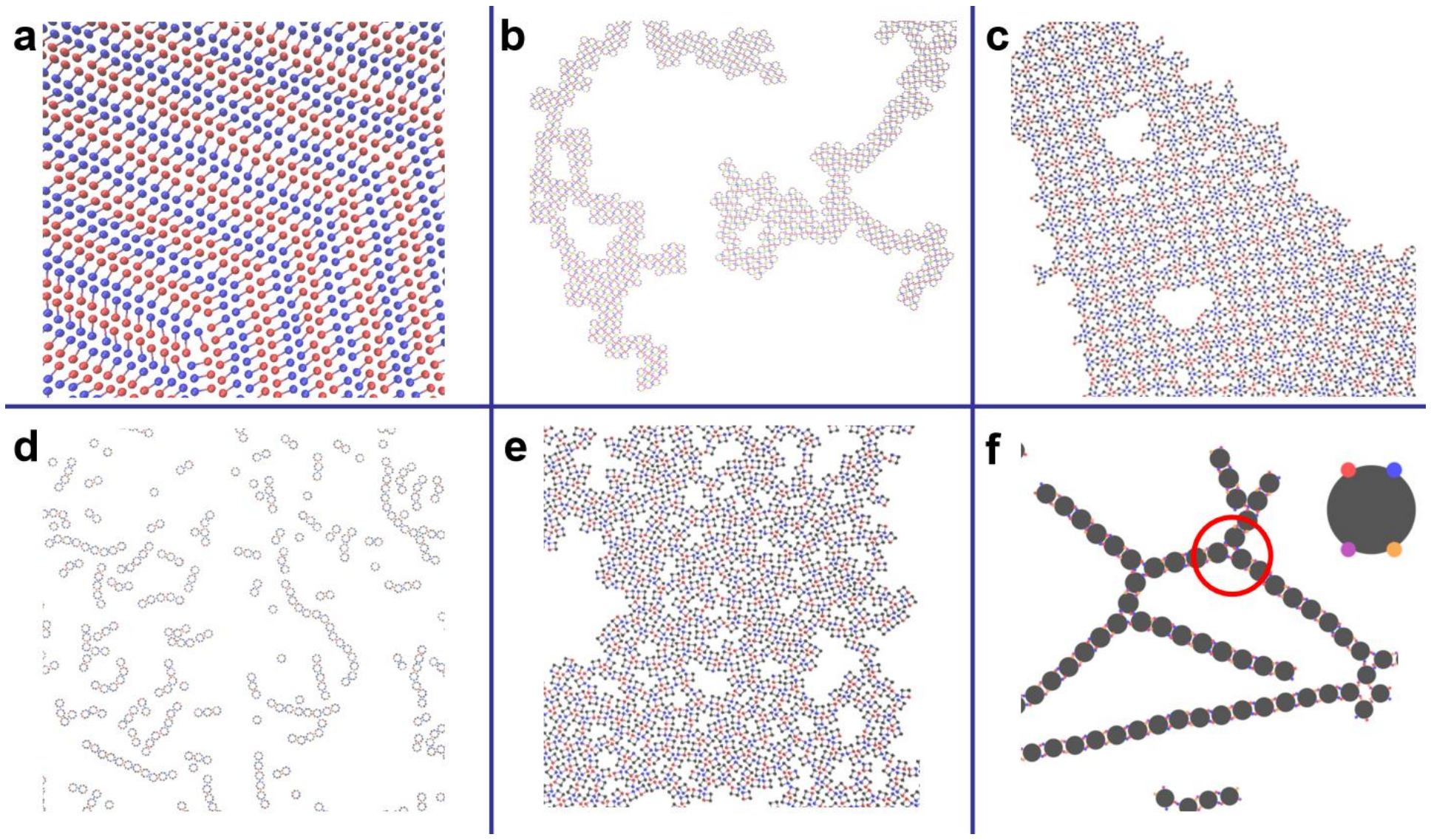

**Fig. S12.** Structures assembled by the failed designs in Fig. 2(i)–(m) and the patchy-colloid model. (a) The dumbbell forms a striped phase with several grain boundaries. (b) The octagon with X-arranged attractive sites forms a square lattice. (c) The $120°$–$60°$ rhombus forms a square superlattice. (d) The regular octagon forms short and flexible chains. (e) The square with adjacent attractive sites forms disordered aggregates. (f) A colloid with a repulsive central sphere and four small attractive patches arranged as shown in the inset. Between different colloids, red patches attract blue patches and purple patches attract orange patches, and all other site pairs interact only through short-range excluded-volume repulsion. These interaction rules are compatible with kagome coordination, but the colloids predominantly form chains. The red circle marks a rare triangular junction.

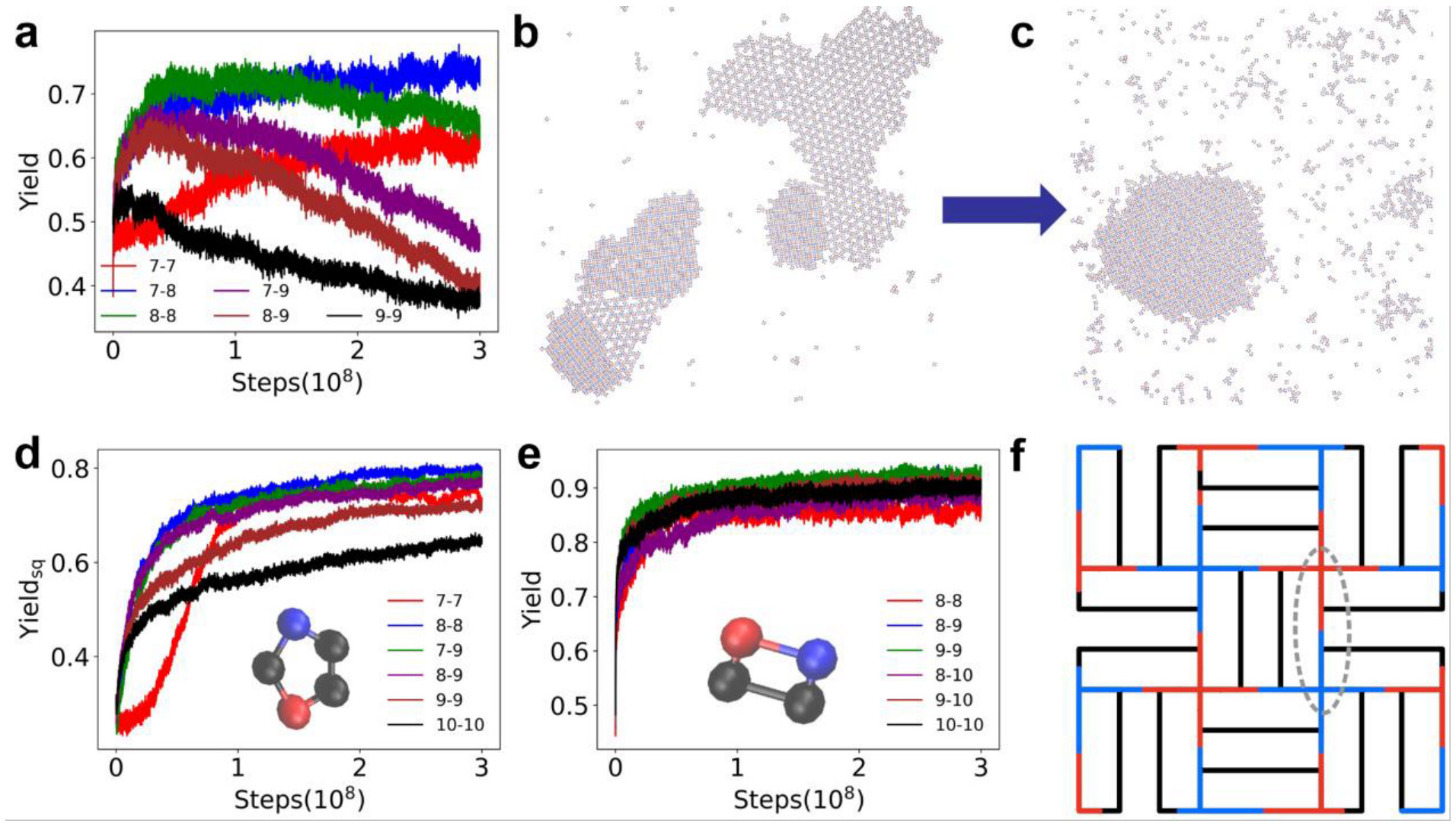

**Fig. S13.** Assembly of the three designs at the 90° tangential-angle boundary. (a) Kagome yield for the square with attractive sites at opposite vertices. (b) An initial configuration containing kagome domains and a small square-lattice region. (c) During subsequent simulation at $(\varepsilon_1, \varepsilon_2)$ = (7, 7), the square region in (b) grows at the expense of the kagome domains and eventually replaces them. (d) Square-lattice yield $\text{Yield}_{\text{sq}}$ for the 90° pentagon, defined as the fraction of monomers belonging to a square lattice. (e) Kagome yield for the rectangle. (f) Schematic square arrangement of rectangles. As indicated by the gray dashed ellipse, two short sides must fit along one long side to avoid core overlap. The long side must therefore be at least twice the short side, a condition not satisfied by the dimensions used here, 1.7 and 0.98.